# Deterministic real-space phase recovery and gigashot optical endurance of polar vortices

Jialiang Chen[1], Alfred Zong[2,3], Sheng-Chih Lin[4], Swarit Ahmed Shadman[1], Sujit Das[5], Ramamoorthy Ramesh[6,7,8], Michael W. Zuerch[4,8,*] & David J. Flannigan[1,†]

[1]Department of Chemical Engineering and Materials Science, University of Minnesota, Minneapolis, MN, USA.
[2]Department of Physics and Department of Applied Physics, Stanford University, Stanford, CA, USA.
[3]Stanford Institute for Materials and Energy Sciences, SLAC National Accelerator Laboratory, Menlo Park, CA, USA.
[4]Department of Chemistry, University of California, Berkeley, CA, USA.
[5]Materials Research Centre, Indian Institute of Science, Bengaluru, India.
[6]Department of Materials Science and Engineering, University of California, Berkeley, CA, USA.
[7]Department of Physics, University of California, Berkeley, CA, USA.
[8]Materials Sciences Division, Lawrence Berkeley National Laboratory, Berkeley, CA, USA.
[*,†]e-mail: mwz@berkeley.edu; flan0076@umn.edu

**Polar vortices in ferroelectric–dielectric superlattices promise ultradense, low-power nanoelectronics, yet harnessing them requires knowing how nanoscale defects govern ultrafast recovery and whether they survive repeated excitation. Here we use real-space ultrafast electron microscopy to resolve 10-nm polar-vortex pairs, isolated topological dislocations and orthogonal domain walls in freestanding $PbTiO_3/SrTiO_3$ superlattice membranes. Geometric phase analysis shows that the apparent strain around an isolated polar-vortex dislocation decays within one to two vortex periods, more compactly than a Volterra dislocation processed at the same resolution, and that domain walls are sharp to within the ~20-nm resolution. After above-bandgap femtosecond photoexcitation suppresses their diffraction-peak intensity by >95% within 20 ps, vortex arrays deterministically recover at the same nanometer positions within 5 μs across $>10^8$ cycles. Across $4.8 \times 10^9$ optical pulses, the recovered vortex contrast shows no measurable decay, establishing gigashot stability of polar-vortex order in freestanding oxide membranes.**

Epitaxial ferroelectric–dielectric superlattices composed of alternating $PbTiO_3$ (PTO) and $SrTiO_3$ (STO) layers host emergent nanoscale polarization topologies, including chiral polar vortices and skyrmions[1–3], stabilized by a delicate competition among electrostatic, elastic, polarization-gradient and bulk Landau energies[4]. Because these sub-10-nm textures combine negative-capacitance electrostatics[5] with reversible tunability under electric fields, mechanical stress, temperature and ultrafast light[6–11], they represent compelling building blocks for low-power post-CMOS nanoelectronics. Increasingly, static microscopy and phase-field studies indicate that switching in real superlattices is governed by nanoscale structural and topological heterogeneities. Atomic dislocations locally reconstruct polar vortices and are predicted to seed their recovery after electrical switching[12], electric-field switching propagates from pre-existing phase boundaries[13], and topological dislocations of the polar texture itself exhibit unconventional non-Volterra elasticity[14,15].

Connecting this defect-scale landscape to ultrafast nonequilibrium operation confronts two bottlenecks. First, although femtosecond X-ray scattering has revealed subterahertz collective vortex modes, transient labyrinthine fluctuations and photoinduced supercrystal transitions[6,11,16,17], spatially averaged diffraction across micrometer-scale beams is blind to local variations, so it remains unknown how individual polar-vortex dislocations distort the vortex lattice in real space and whether optically melted vortex arrays re-nucleate stochastically or lock deterministically onto fixed nanometer coordinates[18]. Second, whereas bias cycling and photo-assisted charge trapping often degrade switchable polarization via electrode injection, vacancy drift and domain-wall pinning depending on contact architecture[19,20], contactless above-bandgap optical excitation in PTO/STO superlattices can itself drive slow carrier-mediated domain restructuring or irreversible trapping into metastable supercrystals[6,11,21–23]. Whether a locally registered polar-vortex array can survive billions of above-bandgap excitation cycles without cumulative heating, boundary drift or phase scrambling, particularly in ultrathin freestanding membranes lacking a bulk epitaxial heat sink and structural support, has remained unknown.

Here we address both bottlenecks in real space by combining pulsed-beam bright-field ultrafast electron microscopy (UEM)[24–28] with geometric phase analysis (GPA)[29] on freestanding $[PTO_{16}/STO_{16}]_{\{3,5\}}$ polar-vortex membranes[1,30,31], which release the polar texture from substrate clamping and are compatible with transmission electron imaging and heterogeneous microelectronic device integration. Capturing 10-nm vortex pairs and coexisting orthogonal domains across nearly micrometer-wide fields of view, we show that the apparent strain around a topological dislocation decays within one to two vortex periods, more compactly than a Volterra dislocation at the same resolution, and that ~89° domain walls are sharp to within the ~20-nm resolution. After above-bandgap (343 nm) femtosecond photoexcitation quenches vortex diffraction contrast on picosecond timescales, the multivariant array returns to identical nanometer coordinates cycle after cycle. Extending this contactless optical drive across billions of pulses reveals no measurable decay of the recovered vortex contrast, highlighting the high endurance of topological polar textures for potential ultrafast memory and computing applications.

## Imaging polar vortices with pulsed electrons

Stroboscopic real-space imaging of nanoscale ferroics in freestanding membranes requires repetition rates low enough for the specimen to return to a reproducible state between laser shots, while packing enough photoelectrons into each picosecond packet without the degradation of space-charge blurring. We study substrate-released freestanding $[PTO_{16}/STO_{16}]_{\{3,5\}}$ superlattice membranes comprising three or five repeats of 16-unit-cell PTO/STO bilayers transferred onto electron-transparent 20-nm- and 10-nm-thick $Si_3N_4$ windows, respectively[30,31] (Methods). Within each PTO layer, alternating clockwise and counter-clockwise polar-vortex tubes (~5 nm wide) pair into periodic stripes with an ~10-nm in-plane repeat[1,2,4]. Using 258-nm photoemission from a Wehnelt-apertured $LaB_6$ source[28] at $f_{rep}$ = 10 kHz (i.e., 100 μs inter-pulse spacing; Fig. 1a), a 10-min unpumped bright-field UEM exposure directly resolves ~10-nm vortex-pair fringes and coexisting orthogonal domains across an ~900-nm field of view (Fig. 1b; Methods).

A whole-image 2D fast Fourier transform (FFT) and radial profile along $q_{\parallel}$ (Fig. 1c) reveal a sharp fundamental reflection at $q_1 \approx 0.10$ $nm^{-1}$ (~10-nm vortex-pair period) accompanied by a weaker second harmonic at $2q_1 \approx 0.20$ $nm^{-1}$. Across bright-field bend contours, this $2q_1$ signal scales quadratically with the fundamental contrast and vanishes inside contour troughs, consistent with asymmetric dynamical diffraction across clockwise/counter-clockwise vortex pairs, which produces one rounded bright peak and a sharper dark trough per ~10-nm pair rather than separately resolved 5-nm sub-fringes (Extended Data Fig. 1, Methods and Supplementary Note 2). Benchmarking against a 4-s thermionic TEM micrograph from an adjacent window (Fig. 1d,e) confirms comparable fringe signal-to-noise ratios (SNRs) and multi-hundred-nanometer stripe coherence, verifying that picosecond photoelectron packets preserve native vortex contrast (Methods and Supplementary Note 1).

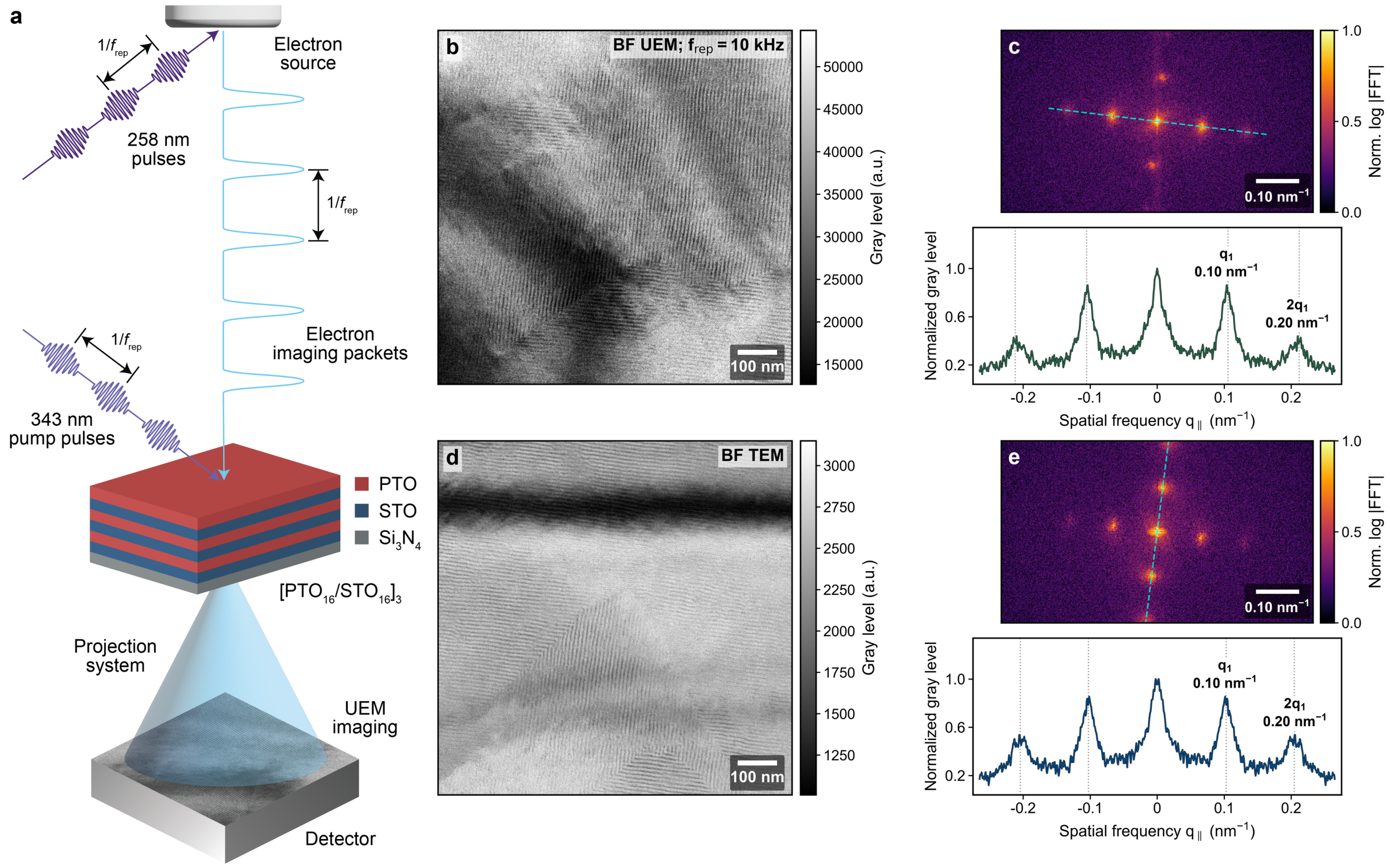

**Fig. 1 | Pulsed-beam UEM and thermionic TEM imaging of polar-vortex superlattices. a**, Schematic of the pulsed-beam UEM geometry combining *in situ* 343-nm femtosecond specimen photoexcitation with 258-nm photoemission from a $LaB_6$/Ta-aperture Wehnelt electron source (three bilayer repeats, $[PTO_{16}/STO_{16}]_3$, illustrated for clarity; the 4° angle between the optical pump and incident electron wavevector $\mathbf{k}_i$ is exaggerated). **b**, Unpumped plan-view bright-field UEM micrograph of freestanding $[PTO_{16}/STO_{16}]_5$ on a 10-nm-thick $Si_3N_4$ window (896 × 896 $nm^2$) acquired at pulse repetition rate $f_{rep}$ = 10 kHz and 10-min total integration (15 stacked 40-s exposures; ~130 $e^-$

per packet; Methods). **c**, Whole-image 2D FFT of **b** (top) and unit-normalized radial profile along $q_{\parallel}$ (cyan dashed line, bottom), resolving the 0.10 $nm^{-1}$ fundamental reflection (~10-nm clockwise/counter-clockwise vortex pairs) and its 0.20 $nm^{-1}$ second harmonic (Extended Data Fig. 1). **d,e**, Conventional 4-s thermionic bright-field TEM micrograph (**d**) and corresponding 2D FFT and radial profile along the orthogonal variant (**e**) from an adjacent window of the same specimen.

Pulsed-electron vortex imaging also extends down to rapid single-frame exposures suitable for multi-hour stroboscopic mapping. Doubling the repetition rate to $f_{\mathrm{rep}}$ = 20 kHz enables a single 90-s exposure (a nearly sevenfold shorter integration than Fig. 1b) that clearly resolves coexisting orthogonal vortex variants (~10-nm pair period) and their $2q_1$ harmonic across bright-field bend contours (Extended Data Fig. 2a–c). Split-image Fourier ring correlation confirms an isotropic spatial resolution of 6.7 nm, well below the 10-nm vortex-pair period, while two-beam diffraction contours amplify local fringe visibility nearly threefold (Extended Data Fig. 2d,e, Methods and Supplementary Note 1), establishing the sensitivity needed to track individual defects and nonequilibrium dynamics.

## Non-Volterra strain at vortex defects

How do individual topological defects and domain boundaries perturb the surrounding polar-vortex lattice in real space? Whereas coherent X-ray scattering averages satellite intensities across tens of micrometers[11,16], wide-field pulsed-electron micrographs capture both defect motifs previously examined separately by static or biased electron microscopy[12,13] within a single landscape (Fig. 2a): an edge-like dislocation where a single vortex pair terminates (Fig. 2b), and a sharp domain wall across which the in-plane vortex-tube axes rotate by 89.1° (Fig. 2c). The dislocation in Fig. 2b is a topological defect of the 10-nm dipolar vortex superlattice, a terminating clockwise/counter-clockwise vortex pair. Extending Bragg-filtered GPA[29,32] to pulsed-electron micrographs, we demodulate the periodic vortex intensity modulation $I(\mathbf{r})$:

$$I(\mathbf{r}) = I_0(\mathbf{r}) + \sum_n A_{\mathbf{q}_n}(\mathbf{r}) \cos\left[2\pi\mathbf{q}_n \cdot \mathbf{r} + \phi_{\mathbf{q}_n}(\mathbf{r})\right] \tag{1}$$

where $\mathbf{q}_1$ ($|\mathbf{q}_1| \approx 0.106\ \mathrm{nm}^{-1}$) is the primary vortex-pair wavevector, $A_{\mathbf{q}_1}(\mathbf{r})$ is the local modulation amplitude and $\phi_{\mathbf{q}_1}(\mathbf{r})$ is the geometric phase extracted from the inverse Fourier transform of the filtered $\mathbf{q}_1$ reflection (~20-nm spatial resolution set by the Fourier aperture; Methods).

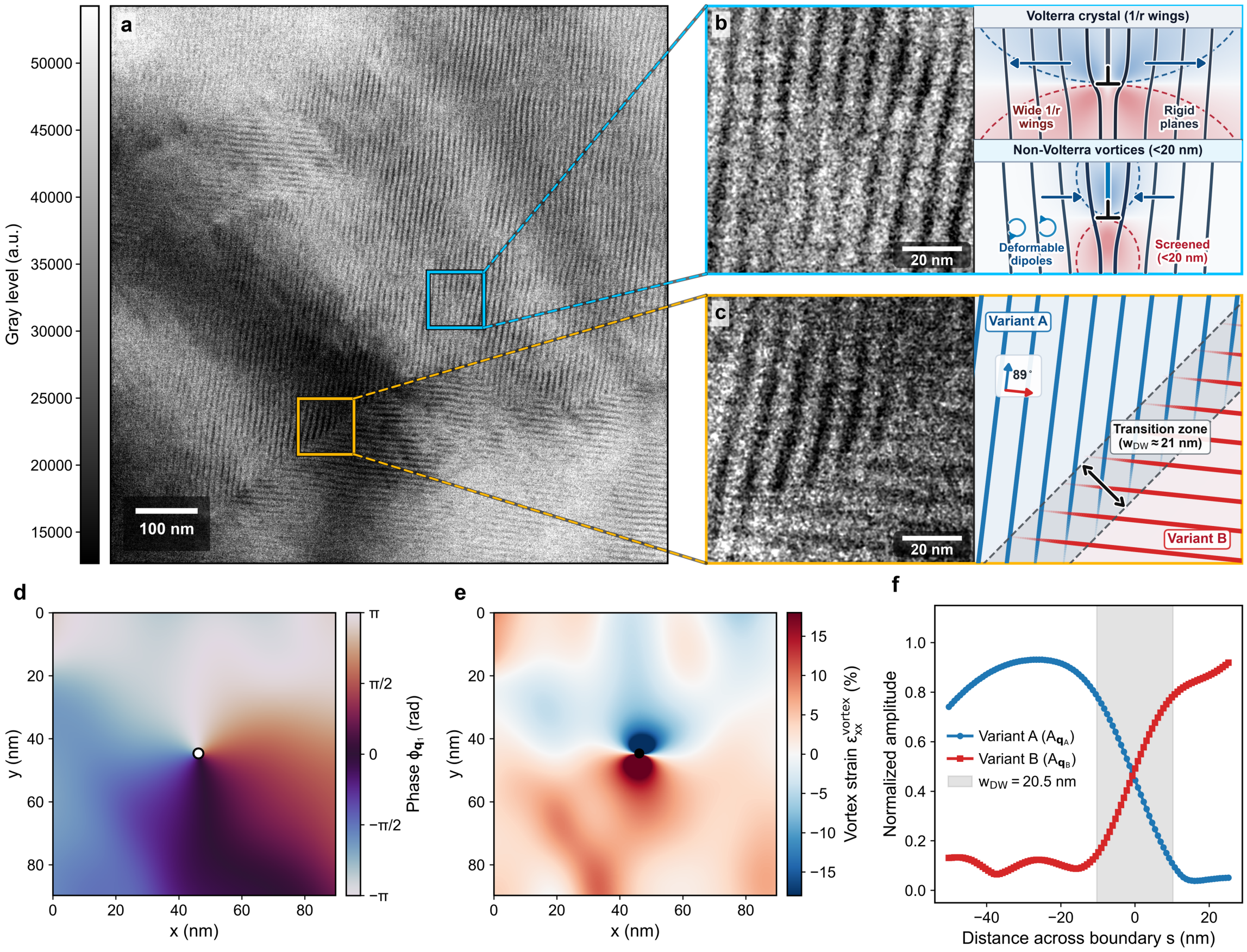

**Fig. 2 | Defect-scale geometric phase metrology and non-Volterra strain.** **a**, Unpumped bright-field UEM micrograph ($f_{\mathrm{rep}}$ = 10 kHz; 896 × 896 $\mathrm{nm}^2$) of freestanding $[\mathrm{PTO}_{16}/\mathrm{STO}_{16}]_5$ highlighting an isolated polar-vortex dislocation (cyan box) and an orthogonal domain wall (gold box). Scale bar, 100 nm. **b**,**c**, Magnified UEM views (89.7 × 89.7 $\mathrm{nm}^2$) and adjacent schematics of the vortex-lattice dislocation (**b**) and 89.1° domain wall (**c**). Scale bars, 20 nm. In **b**, the two-tier schematic contrasts a classical Volterra crystal dislocation (top; rigid planes produce wide, long-range $1/r$ butterfly-wing strain lobes) with a non-Volterra polar-vortex dislocation (bottom; deformable dipolar vortex tubes and interfacial electrostatic screening confine teardrop strain lobes within <20 nm). **d**, Geometric phase map $\phi_{\mathbf{q}_1}(\mathbf{r})$ of **b**, revealing a quantized $2\pi$ phase singularity ($w = -1$; white circle) at the dislocation core. **e**, Mesoscale vortex-lattice normal strain $\varepsilon_{xx}^{\mathrm{vortex}}(\mathbf{r})$ exhibiting laterally compact compressive (blue) and tensile (red) teardrop lobes around the core (colour scale capped at ±18%; forward-modelled elasticity benchmark in Extended Data Fig. 3). **f**, Cross-boundary modulation amplitudes $A_{\mathbf{q}_\mathrm{A}}$ and $A_{\mathbf{q}_\mathrm{B}}$ across the domain wall in **c**, yielding a resolution-limited apparent transition width $w_{\mathrm{DW}} = 20.5 \pm 0.8$ nm (±1 s.e.; Methods).

Mapping $\phi_{\mathbf{q}_1}(\mathbf{r})$ around the bifurcation in Fig. 2b reveals a discrete phase singularity at the termination core (Fig. 2d). Integrating the phase gradient around closed concentric contours $C$ encircling the core (Methods) yields a quantized topological winding number,

$$\oint_C \nabla \phi_{\mathbf{q}_1}(\mathbf{r}) \cdot d\mathbf{l} = 2\pi w \tag{2}$$

with $w = -1$, corresponding to one terminating vortex-pair repeat of $b_{\mathrm{vortex}} = 1/|\mathbf{q}_1| \approx 9.5$ nm. Differentiating this continuous phase field along $\mathbf{q}_1$ maps the fractional compression and dilation of local vortex-pair spacing, the mesoscale vortex-lattice normal strain $\varepsilon_{xx}^{\mathrm{vortex}}(\mathbf{r})$ (Methods), revealing opposing compressive

(blue) and tensile (red) lobes above and below the core (Fig. 2e and Supplementary Note 3). This field measures local spacing distortions of the mesoscale dipolar texture, distinct from atomic-lattice strain, and provides a real-space test of non-Volterra elasticity predicted in topological polar textures[14,15].

Comparing the directional shape of these experimental strain lobes against forward-modelled dislocations processed at identical spatial resolution[32] reveals a departure from classical crystal dislocations (Fig. 2b, schematics, and Extended Data Fig. 3). Here the lobe aspect ratio—the lateral width perpendicular to the vortex tubes divided by the axial reach along them—diagnoses whether core mismatch spreads sideways across neighboring periods or remains locally screened. In an atomic crystal governed by Volterra elasticity[32], or in a weakly screened stripe lattice[33,34], rigid shear coupling between adjacent planes transmits core mismatch laterally across many periods, producing wide, butterfly-wing $1/r$ strain lobes with aspect ratios well above unity (~1.5–2.2; Fig. 2b, top schematic, and Extended Data Fig. 3b,c). By contrast, the polar-vortex strain lobes form laterally compact teardrops with near-unity aspect ratios (~1.0–1.3), marking the crossover to a screened regime where lateral spreading is arrested within ~10–12 nm on either side of the core, one to two vortex-pair periods, consistent with a screened smectic-like penetration length[33] of ~8–10 nm (Fig. 2b, bottom schematic, and Extended Data Fig. 3a,d–f; Methods and Supplementary Note 3).

We attribute this spatial confinement to the electrostrictive internal deformability and electrostatic screening of polar textures[14,15,35]. Rigid atomic planes and magnetic skyrmions, whose stiff internal modes preserve Volterra elasticity[15], transmit core mismatch over many periods. In ferroelectrics, strong polarization–strain coupling softens internal deformation modes of neighboring polar-vortex tubes, which form continuous electric-dipole flux loops clamped electrostatically and elastically by the interleaved $SrTiO_3$ spacers[1,4,36]. Near a dislocation core, adjacent vortex tubes reshape their internal polarization profile to absorb shear mismatch locally[14,15], while stretching or compressing tube spacing away from the equilibrium ~10-nm period incurs a steep electrostatic depolarization ($\nabla \cdot \mathbf{P}$) penalty that heals spacing distortions within one to two pairs.

Demodulating the orthogonal reflections $\mathbf{q}_A$ and $\mathbf{q}_B$ across the 89.1° domain boundary in Fig. 2c likewise reveals an abrupt variant crossover with an apparent 10–90% width of $w_{DW} = 20.5 \pm 0.8$ nm (±1 s.e. across parallel wall profiles), at the ~20-nm spatial resolution of the Fourier filter, indicating an intrinsic wall width at or below two vortex periods (Fig. 2f)[4,37–39]. Together, the <20-nm lateral confinement of dislocation strain and sharp ~89° domain switching show that defects perturb the polar-vortex lattice only locally. Much as crystal dislocations and phase boundaries seed, mediate or pin static and electrically switched domains[12,13,40], this network of sharp, localized defects and twin boundaries could act as fixed nanoscale anchors for the translational phase of the vortex array during nonequilibrium excitation.

## Reversible melting and nanometer phase recovery

To test whether the vortex array repeatably recovers its nanometer phase across ultrafast photoinduced suppression cycles, we performed stroboscopic pump–probe UEM on freestanding $[PTO_{16}/STO_{16}]_3$ membranes under above-bandgap femtosecond laser excitation (343 nm, 3.61 eV, 240 fs). Whereas spatially averaged X-ray diffraction[6,11,16,17] and ultrafast nanobeam electron diffraction[41] record Bragg-spot intensities and widths without directly resolving whether domains and defects re-form randomly or deterministically in real space, stroboscopic electron imaging, previously used to map order-parameter domain envelopes in dark-field mode[18], here directly resolves individual 10-nm polar-vortex fringes across $>10^8$ separate excitation-and-recovery cycles. If optically suppressed vortex stripes re-nucleated at random nanometer positions from shot to shot, their peaks and troughs would average to uniform grey contrast even if vortex order reformed every cycle; resolving sharp real-space fringes requires the vortices to lock back onto identical nanometer coordinates shot after shot.

Comparing paired micrographs recorded 65 ps before each laser shot (after 5 μs of recovery from the preceding pulse) and 20 ps after excitation at an incident fluence $F = 0.75$ mJ $cm^{-2}$ ($f_{rep}$ = 200 kHz, $1.2 \times 10^8$ cycles per 10-min exposure; Methods) captures both recovery and ultrafast suppression (Fig. 3). After each 5-μs inter-pulse interval, the pre-pump state resolves coexisting orthogonal Variant A and Variant B stripe domains (89.0° intersection, ~10-nm period) across the field of view, with azimuthal 2D FFT peaks rising 15- and 90-fold above the high-frequency noise floor (Fig. 3a,c). This persistent real-space fringe visibility shows that the texture returns to the same nanometer positions after each of $1.2 \times 10^8$ cycles.

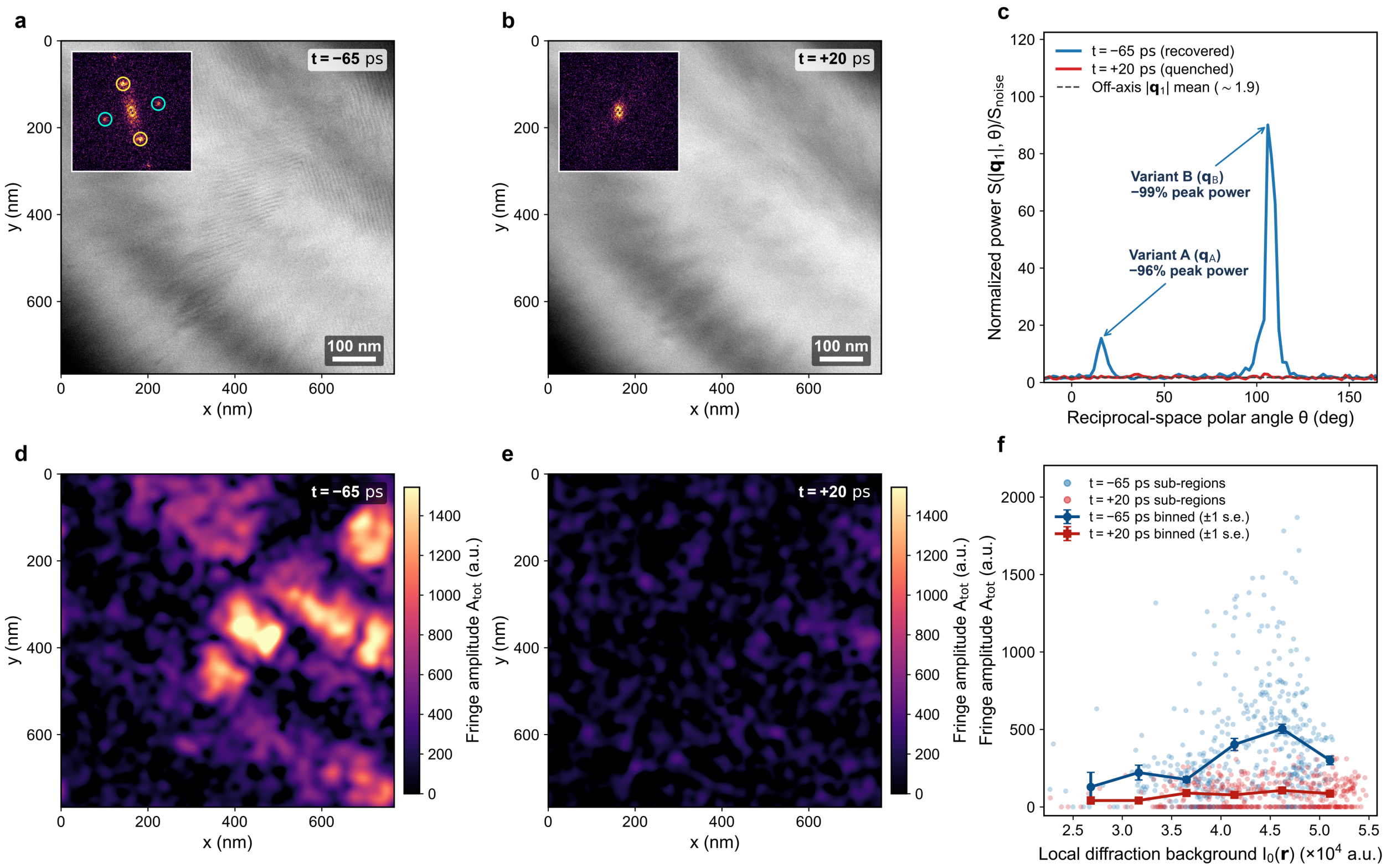

**Fig. 3 | Reversible photoinduced polar-vortex suppression and nanometer phase recovery.** **a**,**b**, Paired pre-pump ($t = -65$ ps, **a**) and post-pump ($t = +20$ ps, **b**) bright-field UEM micrographs of freestanding $[PTO_{16}/STO_{16}]_3$ on 20-nm-thick $Si_3N_4$ under 343-nm excitation (incident fluence $F = 0.75$ mJ $cm^{-2}$, $f_{rep} = 200$ kHz, $1.2 \times 10^8$ cycles per frame; Methods). Scale bars, 100 nm. Upper-left insets: matched-scale 2D FFT power spectra normalized by the high-frequency noise floor (logarithmic scale; $\pm 0.22$ $nm^{-1}$) marking orthogonal Variant A ($\mathbf{q}_A$, cyan) and Variant B ($\mathbf{q}_B$, yellow; 89.0°). **c**, Noise-normalized azimuthal FFT power profile $S(|\mathbf{q}_1|, \theta)/S_{noise}$ around the 0.090–0.116 $nm^{-1}$ vortex ring, showing 96% ($\mathbf{q}_A$) and 99% ($\mathbf{q}_B$) suppression of integrated above-background diffraction-peak power at +20 ps without elevation of the off-axis baseline (dashed line). **d**,**e**, Spatially resolved background-noise-subtracted fringe amplitude $A_{tot}(\mathbf{r})$ at $t = -65$ ps (**d**) and $t = +20$ ps (**e**) on an identical colour scale (Methods). **f**, Fringe amplitude $A_{tot}$ versus local diffraction background intensity $I_0(\mathbf{r})$ across $32 \times 32$ $nm^2$ sub-regions of the membrane (faint circles, individual sub-regions with $N_{pre} = 474$ and $N_{post} = 426$; solid symbols, binned averages ± 1 s.e.m.), demonstrating uniform 76% amplitude suppression across regions of matched background image brightness ($N = 420$ spatially matched sub-region pairs; Methods).

At $t = +20$ ps after optical excitation, periodic vortex fringes quench across both variants in real and reciprocal space (Fig. 3b). To distinguish amplitude suppression of the polar-vortex modulation from orientational melting into a disordered stripe labyrinth, we examine the azimuthal FFT power profile around the $|\mathbf{q}_1| \approx 0.10$ $nm^{-1}$ ring (Fig. 3c). The two sharp diffraction peaks quantify aligned orthogonal domains, whereas the baseline between them tracks disordered or curved stripe orientations. At +20 ps, integrated above-background diffraction-peak power collapses by 96% (Variant A) and 99% (Variant B) while the off-axis baseline between peaks shows no transient rise (Supplementary Note 4), excluding, at this delay, transient labyrinthine fluctuations[11] or orientational scrambling into an isotropic ring. The suppression is consistent with ultrafast photocarrier screening of the internal depolarization field.

Although macroscopic drumhead flexing of the freestanding membrane occurs on microsecond-to-nanosecond (megahertz) acoustic timescales, far slower than 20 ps, we also test directly whether local tilt changes, reflected in the slowly varying bright-field background $I_0(\mathbf{r})$ across bend contours, contribute to the apparent quench. Comparing background-noise-subtracted[42] fringe amplitude $A_{\mathrm{tot}}(\mathbf{r})$ across spatially matched $32 \times 32\ \mathrm{nm}^2$ sub-regions at identical $I_0$ reveals a uniform 76% amplitude reduction (~94% in squared amplitude; Fig. 3d–f; Methods). Registered 10-nm fringes recover within 5 μs after this intrinsic ultrafast suppression.

## Resilience across above-bandgap optical fluences

Repeated above-bandgap excitation at elevated fluences can drive cumulative thermal depolarization, carrier-trapping domain reorganization or irreversible conversion into three-dimensional supercrystals[6,11,21–23], risks accentuated in an ultrathin freestanding membrane lacking a bulk epitaxial heat sink. To test whether the recovered vortex array and its domain-wall network remain pinned across an eightfold span in photocarrier excitation, we compared co-registered pre-pump ($t = -100$ ps, $f_{\mathrm{rep}} = 200$ kHz, $1.1 \times 10^8$ cycles per stack) micrographs of freestanding $[\mathrm{PTO}_{16}/\mathrm{STO}_{16}]_3$ across incident fluences $F = 0.075$, 0.30 and 0.60 $\mathrm{mJ\ cm}^{-2}$ (Fig. 4a–c; Methods). Across all three fluences, coexisting orthogonal Variant A and Variant B stripe domains remain sharply resolved in real and reciprocal space.

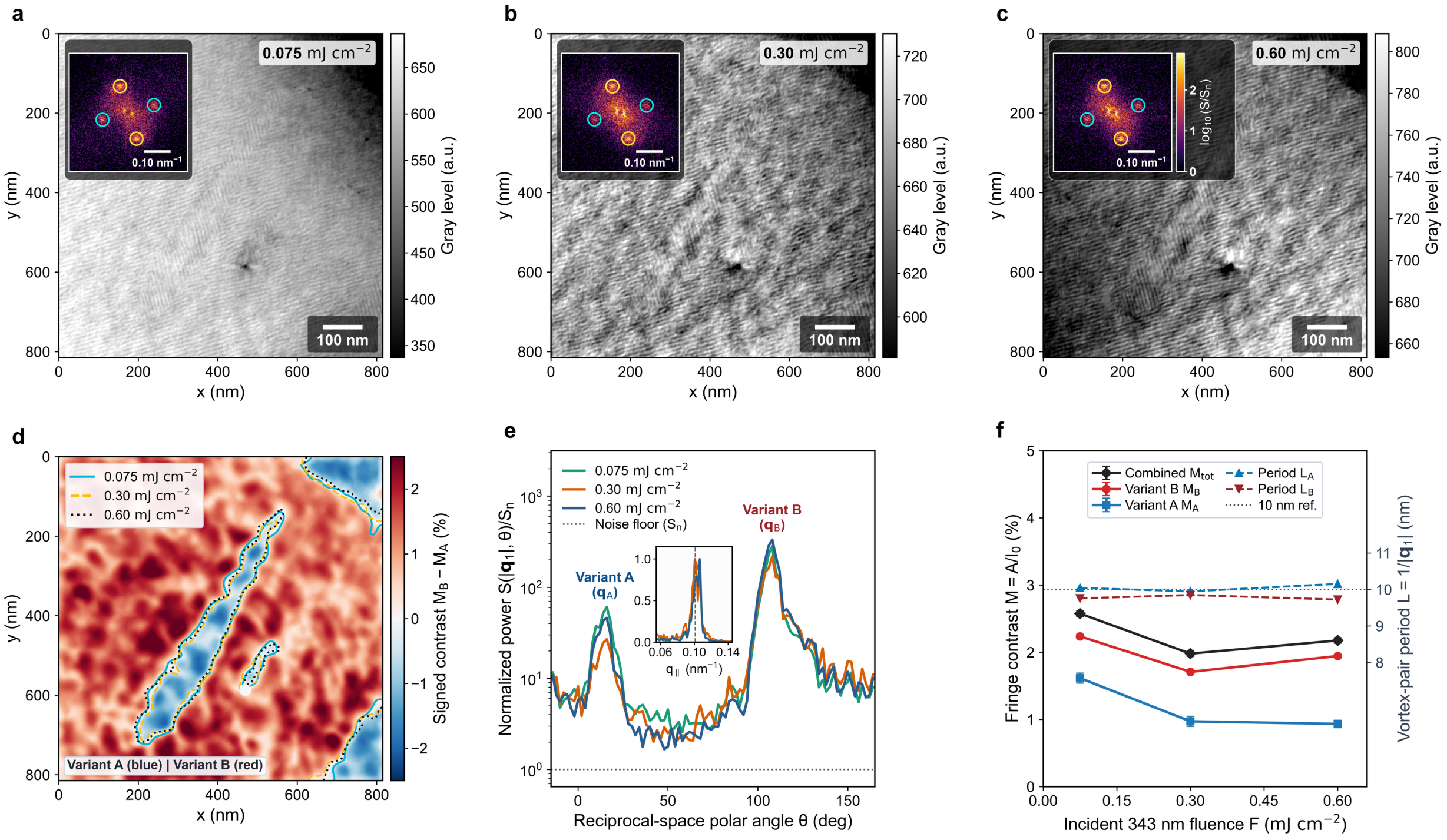

**Fig. 4 | Multi-fluence pre-pump recovery and domain-wall pinning across above-bandgap fluences.** **a**–**c**, Fiducial-co-registered pre-pump bright-field UEM micrographs ($t = -100$ ps, $f_{\mathrm{rep}} = 200$ kHz, $1.1 \times 10^8$ pulses per 560-s stack; $815 \times 815\ \mathrm{nm}^2$ common subfield) of freestanding $[\mathrm{PTO}_{16}/\mathrm{STO}_{16}]_3$ at incident 343-nm fluences of $F = 0.075$

mJ cm$^{-2}$ (**a**), 0.30 mJ cm$^{-2}$ (**b**) and 0.60 mJ cm$^{-2}$ (**c**; Methods). Scale bars, 100 nm. Upper-left insets: normalized 2D FFT power spectra ($\log_{10}[S(\mathbf{q})/S_n]$; scale bars, 0.10 nm$^{-1}$) marking $\mathbf{q}_A$ (cyan) and $\mathbf{q}_B$ (gold). **d**, Three-fluence mean signed contrast map $M_B(\mathbf{r}) - M_A(\mathbf{r})$ overlaid with domain-wall contours at 0.075 mJ cm$^{-2}$ (solid cyan), 0.30 mJ cm$^{-2}$ (dashed gold) and 0.60 mJ cm$^{-2}$ (dotted black), demonstrating domain-wall pinning across the eightfold fluence span (quantitative offset and correlation audits in Methods). **e**, Normalized azimuthal FFT power profiles $S(|\mathbf{q}_1|, \theta)/S_n$; inset shows superimposed peak-normalized radial profiles across $+\mathbf{q}_B$ (~0.10 nm$^{-1}$). **f**, Background-normalized fringe contrast $M = A/I_0$, where $A$ is the background-noise-subtracted fringe amplitude (solid curves, left axis: Variant A $M_A$, Variant B $M_B$ and 90th-percentile combined active-domain contrast $M_{tot}$, shown ± 1 s.e. from 64 × 64 nm$^2$ spatial block bootstrap), and vortex-pair periods $L_{A,B} = 1/|\mathbf{q}_{A,B}|$ (dashed curves, right axis) versus fluence.

To compare vortex order across fluences independently of local illumination gradients, we normalize the background-noise-subtracted fringe amplitude $A$ in each variant by the local bright-field background, $M = A/I_0$ (Methods). Mapping the signed domain contrast $M_B(\mathbf{r}) - M_A(\mathbf{r})$ confirms that Variant A/B domain walls superimpose across the entire eightfold fluence span with median contour offsets of 4.2–6.1 nm, well within the ~14-nm spatial resolution of the Fourier filter (Fig. 4d). Azimuthal and radial FFT profiles likewise overlap at $|\mathbf{q}_1| \approx 0.10$ nm$^{-1}$ with invariant ~10-nm vortex-pair periods across both variants (Fig. 4e,f). Combined active-domain fringe contrast $M_{tot}$ persists at ~2.0–2.6% without monotonic decay across the eightfold fluence span, dipping modestly at 0.30 mJ cm$^{-2}$ under a slight bend-contour shift before rebounding at 0.60 mJ cm$^{-2}$ (2.17 ± 0.04% versus 2.57 ± 0.04% at 0.075 mJ cm$^{-2}$; Fig. 4f and Supplementary Note 4), showing no progressive thermal depolarization. The effective 343-nm optical penetration depth (≥48 nm; Methods)[23] exceeds the 38-nm membrane thickness, so all three bilayers are optically excited through the stack. Nominal incident fluences up to 0.60–0.75 mJ cm$^{-2}$ (~$10^{18}$–$10^{20}$ cm$^{-3}$ photocarriers) access a reversible depolarization-screening regime[17,21,22] below the multi-pulse incident fluences (1.15–2.3 mJ cm$^{-2}$) that drive cumulative vortex-network restructuring[23] or single-shot conversion into persistent three-dimensional supercrystals[6,11] with millisecond boundary coarsening[43].

## Contactless gigashot optical endurance

For polar-vortex superlattices to function as reliable opto-ferroic building blocks, recovery must endure billions of above-bandgap cycles without loss of vortex contrast or domain-wall migration. We benchmarked multi-hour contactless endurance by streaming and co-registering 300 consecutive 40-s exposures of freestanding $[PTO_{16}/STO_{16}]_3$ ($F = 0.20$ mJ cm$^{-2}$, $f_{rep} = 200$ kHz, $t = -2.5$ ps) across 6.7 h of continuous 343-nm pumping, delivering $4.8 \times 10^9$ optical pulses across an ~886-nm field of view with 0.12-nm net drift (grouped into 20 sequential 10-min intervals; Fig. 5, Methods and Supplementary Note 5).

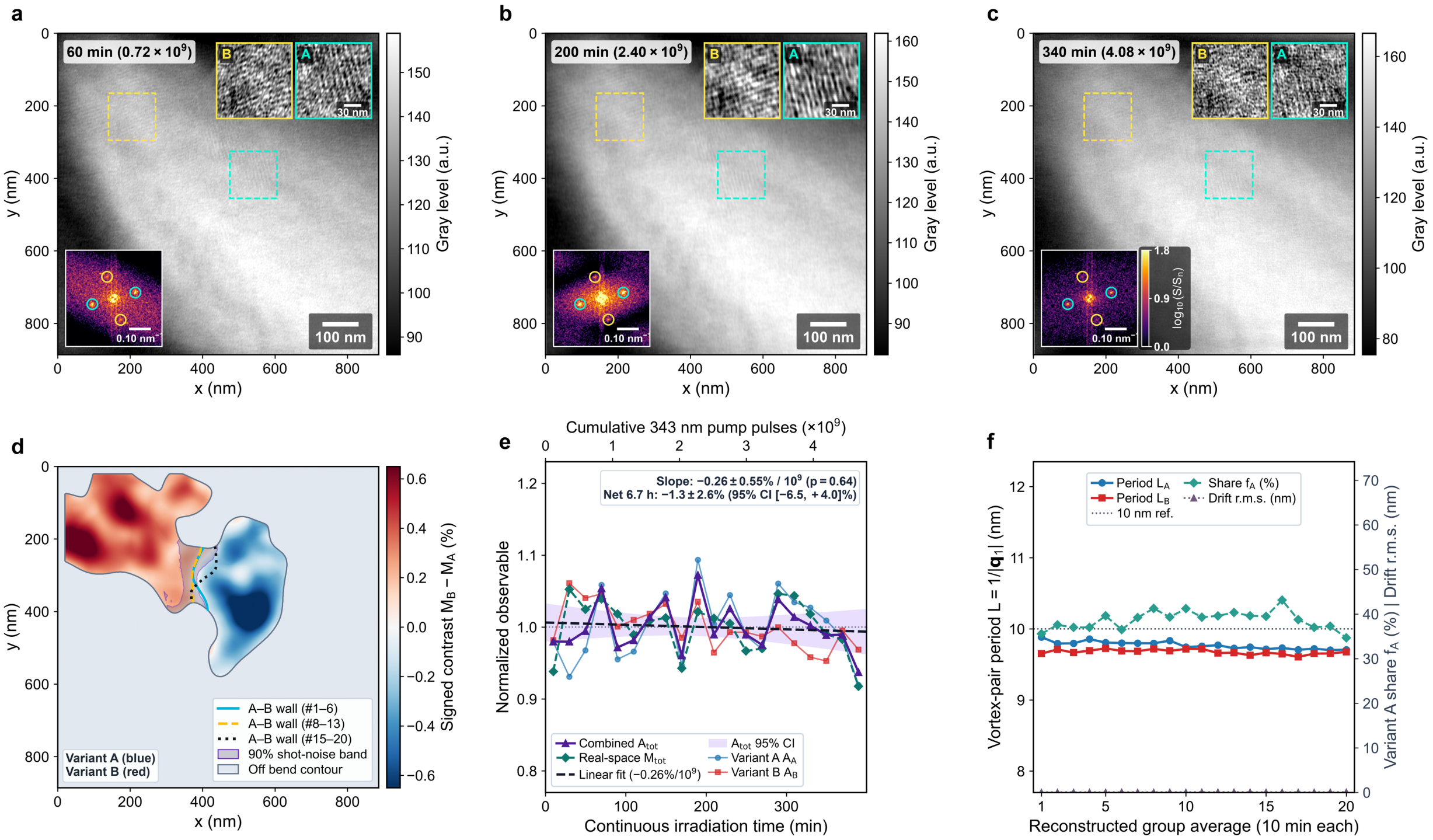

**Fig. 5 | Contactless gigashot optical endurance and domain-wall stability across $4.8 \times 10^9$ cycles.** **a**–**c**, Co-registered equal-dose 60-min bright-field UEM averages (90 consecutive 40-s exposures per block; $886 \times 886$ $nm^2$ subfield; scale bars, 100 nm) of freestanding $[PTO_{16}/STO_{16}]_3$ during 6.7 h of continuous 343-nm pumping ($F = 0.20$ mJ $cm^{-2}$, $f_{rep} = 200$ kHz, $t = -2.5$ ps) centered at 60 min ($0.72 \times 10^9$ pulses, Frames #1–6, **a**), 200 min ($2.40 \times 10^9$ pulses, Frames #8–13, **b**) and 340 min ($4.08 \times 10^9$ pulses, Frames #15–20, **c**; Methods). Upper-right insets magnify co-registered $130 \times 130$ $nm^2$ Variant B (gold) and Variant A (cyan) cores (scale bars, 30 nm); lower-left insets show normalized 2D FFTs (scale bars, 0.10 $nm^{-1}$). **d**, Run-averaged signed contrast map $M_B(\mathbf{r}) - M_A(\mathbf{r})$ within the continuously illuminated bend-contour band (off-contour background shaded grey), overlaid with unbroken $M_B = M_A$ domain-wall contours from **a** (solid cyan), **b** (dashed gold) and **c** (dotted black) and the empirical 90% stationary shot-noise localization band (violet shading; Methods). **e**, Normalized 20-frame endurance trajectories (10-min intervals) comparing single-variant diffraction amplitudes ($A_A$, $A_B$) with tilt-compensated combined amplitude $A_{tot}$ (purple triangles), its linear regression trendline (black dashed line) and autocorrelation-robust 95% confidence band (violet shading), alongside active-domain real-space contrast $M_{tot}$ (teal diamonds; Methods). **f**, Vortex-pair periods $L_{A,B}$ (left axis), active Variant A area share $f_A$ and intra-group sub-frame drift spread r.m.s. (right axis) across all 20 intervals.

Equal-dose 1-h averages from the early (60 min; $0.72 \times 10^9$ pulses), mid-run (200 min; $2.40 \times 10^9$ pulses) and late (340 min; $4.08 \times 10^9$ pulses) stages of the experiment resolve unchanged orthogonal Variant A and Variant B vortex stripes (~87° intersection; Fig. 5a–c). Because bright-field electron diffraction illuminates vortex fringes only along active bend contours, we map the signed variant contrast $M_B(\mathbf{r}) - M_A(\mathbf{r})$ within the continuously illuminated contour band, shading unilluminated off-contour regions grey (Fig. 5d; Methods). Across this active band, the domain boundary between Variants A and B remains stationary within the spatial resolution and shot-noise uncertainty of the measurement over the 6.7-h run, overlapping within 4.3 nm through the first 200 min and remaining confined within the shaded 90% stationary shot-noise band throughout (Fig. 5d and Supplementary Note 5). We attribute minor late-stage contour curvature to finite electron counting statistics and gentle bend-contour relaxation.

Because slight membrane tilt drift over 6.7 h gradually shifts diffraction contrast between the two orthogonal variants ($A_\mathrm{A}$ and $A_\mathrm{B}$), we track the combined amplitude $A_\mathrm{tot} = (A_\mathrm{A}^2 + A_\mathrm{B}^2)^{1/2}$ normalized to its run mean to evaluate overall vortex stability (Fig. 5e). Across all 20 intervals ($4.8 \times 10^9$ pulses), $A_\mathrm{tot}$ shows no measurable decay (linear slope $-0.26 \pm 0.55\%$ per $10^9$ pulses, $\pm 1$ s.e., $p = 0.64$; 95% confidence interval $[-6.5\%, +4.0\%]$; Methods), while the real-space contrast $M_\mathrm{tot}$, ~9.7-nm vortex-pair periods ($L_\mathrm{A,B}$) and active Variant A domain share (~39%) remain constant (Fig. 5e,f).

Higher optical fluences can be used to intentionally reconfigure polar domains or translate their boundaries[23,44]. By contrast, electrical cycling in contacted perovskite films must contend with electrode charge injection, oxygen-vacancy migration and interfacial pinning[19,20] (challenges that have motivated $>10^{11}$-cycle van der Waals sliding ferroelectrics[45], silicon-integrated fluorite $HfO_2$[46] and $>10^{10}$-cycle volatile electrical modulation of epitaxial polar skyrmions[47]), whereas contactless optical excitation modulates internal depolarization fields directly through bulk photocarriers without electrode-interface degradation. Our endurance series benchmarks cyclic ultrafast suppression and recovery of the vortex state under moderate above-bandgap driving. Bounding net contrast drift within a few percent across nearly five billion optical shots, without a bulk epitaxial substrate heat sink, establishes a stable operating window for freestanding perovskite membranes.

## Conclusions

By resolving polar-vortex dynamics directly at the single-defect scale, our ultrafast electron microscopy experiments connect nanoscale defect elasticity, deterministic spatial phase recovery and multi-billion-shot optical endurance in one platform. Topological dislocations and ~89° domain walls perturb the vortex lattice within one to two vortex periods, consistent with deformable dipolar vortex tubes and interleaved dielectric spacers that confine structural mismatch. After above-bandgap femtosecond light transiently quenches the vortex contrast, the dipolar array returns to identical nanometer coordinates within microseconds, a real-space phase fidelity that spatially averaged diffraction cannot access. Contactless optical depolarization-field modulation simultaneously circumvents the electrode-injection and vacancy-drift fatigue pathways of contacted perovskites[19,20], complementing electrical endurance milestones in sliding ferroelectrics and epitaxial polar skyrmions[45,47] within a transferable freestanding oxide membrane. The same approach extends to stroboscopic real-space imaging of chiral, skyrmionic, and moiré ferroic topologies in freestanding membranes.

# Methods

## Freestanding superlattice membranes and pulsed-beam UEM

An epitaxial lift-off sacrificial layer of 10-nm-thick $La_{0.7}Sr_{0.3}MnO_3$ was first synthesized on single-crystalline $SrTiO_3$ (001) substrates via reflection high-energy electron diffraction (RHEED)-assisted pulsed laser deposition (PLD). Subsequent to this, epitaxial $[(PbTiO_3)_{16}/(SrTiO_3)_{16}]_{\{3,5\}}$ ($[PTO_{16}/STO_{16}]_{\{3,5\}}$) superlattices[1] comprising five or three bilayer repeats of 16-unit-cell PTO and STO were grown *in situ*, released from the $SrTiO_3$ (001) growth substrate via selective wet etching of the $La_{0.7}Sr_{0.3}MnO_3$ sacrificial layer and transferred onto continuous, electron-transparent 10-nm-thick ($[PTO_{16}/STO_{16}]_5$, total oxide thickness $d \approx 65$ nm; Fig. 1b,d, Fig. 2 and Extended Data Figs. 1-3), and 20-nm-thick ($[PTO_{16}/STO_{16}]_3$, $d \approx 38$ nm; all 200 kHz pump–probe series in Figs. 3–5) freestanding amorphous $Si_3N_4$ TEM windows[30,31] (forming substrate-released, $Si_3N_4$-supported—hereafter ‘freestanding’—superlattice membranes). All pulsed-beam UEM and conventional thermionic bright-field TEM measurements were performed at 200 kV on the UEM instrument at the University of Minnesota driven by a diode-pumped solid-state femtosecond laser (PHAROS, Light Conversion; fundamental $\lambda = 1.03$ μm, 240 fs FWHM) split into specimen-excitation (third harmonic, 343 nm, 4° incidence relative to $\mathbf{k}_i$) and photoelectron-generation (fourth harmonic, 258 nm) beamlines[28,48]. Average photoelectron beam current $I_{\mathrm{pe}}$ obeys

$$I_{\mathrm{pe}} = e f_{\mathrm{rep}} \left(\frac{E_p}{\hbar\omega}\right) \eta \mathrm{CE} \tag{3}$$

where $E_p$ is the incident 258 nm pulse energy at the photocathode, $\hbar\omega$ is the photon energy, $\eta$ is the photoelectric quantum efficiency per incident photon, CE denotes overall gun-to-specimen transmission efficiency through the condenser apertures (extending the gun-aperture collection efficiency of ref. 49 to the specimen plane) and $e$ is the elementary charge[49]. To balance packet space-charge broadening ($\left(\frac{E_p}{\hbar\omega} \cdot \eta\right)$)[50–52] against specimen inter-pulse relaxation[49,53,54], photoelectrons were generated via 258 nm illumination of a $LaB_6$ cathode mounted in a Ta-aperture Wehnelt assembly[28,48,55,56] at $f_{\mathrm{rep}}$ = 10, 20 and 200 kHz, delivering ~300 $e^-$ per packet at 200 kHz in Figs. 3 and 5 (characterized *in situ* via plasma lensing[57] with Gaussian instrument-response standard deviation $\sigma_t = 1.4 \pm 0.4$ ps, 10–90% half-rise $t_{0.5} = 1.8 \pm 0.5$ ps, ~3.3 ps FWHM; noting nonlinear Coulomb packet broadening across gun regimes[51], while remaining sixfold shorter than the +20 ps delay in Fig. 3), ~500 $e^-$ per packet at 200 kHz in Fig. 4, ~130 $e^-$ per packet on the detector (0.125 $e^-$ per pixel per 40 s frame) at 10 kHz in Fig. 1b, and ~16 $e^-$ per packet recorded on the sensor (1.70 $e^-$ per pixel; 92.8 ADU mean after paired 90 s camera dark-reference subtraction) at 20 kHz in Extended Data Fig. 2. Micrographs were recorded at 50,000× nominal magnification (68,543.71× actual detector magnification) on a 16-megapixel CMOS camera (Gatan OneView, 4,096 × 4,096 pixels, 15 μm pixel pitch = 0.218838 nm per pixel across an $896.4 \times 896.4$ $nm^2$ full-sensor field; 0.01837 $e^-$ per ADU at 200 kV). Unlike single-shot deep-learning restoration workflows that apply convolutional neural network (CNN) priors[58,59] and introduce spatial pixel correlations, no CNN or deep-learning denoising was applied to any dataset reported here: all analyses use lossless un-denoised 16-bit stacks (Fig. 1b, Fig. 2, Fig. 3 and Extended Data Figs. 1 and 3, cross-validated directly against the un-filtered 32-bit raw detector stack for Fig. 1b, Fig. 2d and Extended Data Fig. 1), raw 32-bit float detector frames and integer-aligned stacks (Fig. 1d, Fig. 4 and Extended Data Fig. 2), and all 300 un-denoised 8-bit gain-normalized OneView exposures in Fig. 5 (cross-audited frame-by-frame against their paired raw 32-bit `.dm4` files, mean 8 × 8-binned Pearson $r = 0.9843$).

## Optical excitation calibration and photocarrier density estimation

Incident 343 nm ($\hbar\omega = 3.61$ eV) pump fluences ($F$ = 0.075–0.75 mJ $cm^{-2}$) denote nominal $1/e^2$-area fluences $F = 4E_p/(\pi D^2)$—total pulse energy divided by the $1/e^2$ circle area, corresponding to $(1 - e^{-2})F = 0.865F$ spatial mean inside the $1/e^2$ circle and $2F$ peak on-axis Gaussian fluence across the beam-centered ~0.77–0.90 μm UEM field of view (<0.04% ideal Gaussian corner roll-off, within beam-centering tolerance)—determined from the incident pulse energy $E_p$ at the specimen (4° near-normal incidence) and the $D \approx 100$ $\mu$m $1/e^2$ beam diameter measured using an *in situ* pinhole/ablation metrology protocol[60], with temporal overlap ($t = 0$) located via plasma lensing[57]. At 3.61 eV, the amorphous $Si_3N_4$ window ($E_g \approx 5.0$ eV) is transparent, whereas STO (indirect gap 3.25 eV; direct edge 3.75–3.86 eV) is represented by an order-of-magnitude near-edge estimate ($\alpha_{\mathrm{STO}} \approx (1\text{–}2) \times 10^4$ $cm^{-1}$) and tetragonal PTO (optical onset $3.6 \pm 0.1$ eV; higher room-temperature direct edge 3.88 eV) spans an illustrative near-band-edge lower bound[61–64] of $\alpha_{\mathrm{PTO}} \approx 2 \times 10^4$ $cm^{-1}$ up to the $4 \times 10^5$ $cm^{-1}$ (~25 nm attenuation length) value adopted in 343 nm superlattice studies[23]. Across the $[PTO_{16}/STO_{16}]_3$ stack (19.2 nm PTO + 18.7 nm STO, $d \approx 38$ nm), volume-weighted attenuation spans $\alpha_{\mathrm{eff}} \approx 1.5 \times 10^4$ to $2.1 \times 10^5$ $cm^{-1}$ ($1/\alpha_{\mathrm{eff}} \approx 48\text{–}660$ nm $> d$; back-to-front transmission $\exp(-\alpha_{\mathrm{eff}}d) \approx 0.45\text{–}0.94$ and bottom-to-top bilayer mean ratio ~0.59–0.96, indicating depth-attenuated excitation at the upper $\alpha_{\mathrm{PTO}}$ bound). Within an illustrative effective-medium Beer–Lambert scenario assuming front-surface reflectance $R = 0.25$ and unit quantum yield (areal photon fluence $\Phi_0 = F/\hbar\omega$; neglecting multilayer Fabry–Pérot interference, layer-specific local fields and ultrafast recombination), the order-of-magnitude initial per-pulse stack-averaged electron–hole density,

$$n_{\mathrm{eh},0} \approx \frac{(1-R)\Phi_0[1-\exp(-\alpha_{\mathrm{eff}}d)]}{d} \tag{4}$$

evaluates as an initial-density scenario (net absorbed fraction 4.15–41.2% of incident pulse energy; distinct from measured carrier density or inter-pulse residual/trapped charge) to $1.4 \times 10^{18}$–$1.4 \times 10^{19}$ $cm^{-3}$ at 0.075 mJ $cm^{-2}$ (absorbed fluence 3.1–30.9 μJ $cm^{-2}$), $0.38\text{–}3.8 \times 10^{19}$ $cm^{-3}$ at 0.20 mJ $cm^{-2}$ (8.3–82.3 μJ $cm^{-2}$, Fig. 5), $5.7 \times 10^{18}$–$5.7 \times 10^{19}$ $cm^{-3}$ at 0.30 mJ $cm^{-2}$ (12.4–123 μJ $cm^{-2}$), $1.1 \times 10^{19}$–$1.1 \times 10^{20}$ $cm^{-3}$ at 0.60 mJ $cm^{-2}$ (24.9–247 μJ $cm^{-2}$, Fig. 4) and $1.4 \times 10^{19}$–$1.4 \times 10^{20}$ $cm^{-3}$ at 0.75 mJ $cm^{-2}$ (31.1–309 μJ $cm^{-2}$, Fig. 3), operating below the multi-pulse incident fluences where cumulative 343 nm vortex-network and superstripe restructuring (1.15–2.3 mJ $cm^{-2}$)[23] or where single-shot 400 nm excitation drives persistent three-dimensional supercrystal conversion and millisecond boundary coarsening[6,11,43].

## Pulsed-versus-thermionic and rapid-acquisition (20 kHz) image-quality metrology

All micrographs were analyzed at full detector sampling using the unified Gatan OneView hardware scale of 0.218838 nm per pixel (15 μm pixel pitch divided by 68,543.71× actual detector magnification = $896.36 \times 896.36$ $nm^2$ across 4,096 × 4,096 pixels; $808.83 \times 808.83$ $nm^2$ across 3,696 × 3,696 pixels in Fig. 3; `generate_fig1_panels_b_to_e.py` and `generate_fig_s1_20khz_audit.py`). Raw 32-bit float OneView frames apply paired camera dark-reference subtraction (Extended Data Fig. 2), 4-quadrant CMOS scalar and inter-quadrant seam-band leveling, $>4.4\sigma$ $3 \times 3$ MAD hot-pixel despiking and ring-matched Rayleigh axial spike clamping ($|q_{x,y}| \leq 1.5\text{–}2.5\ \Delta q$ for $|\mathbf{q}| \geq 0.024\text{–}0.030$ $nm^{-1}$, preserving natural off-axis speckle variance across $q_{x,y} = 0$ without global row/column mean subtraction). While display 2D FFTs apply $\log_{10}(|F(\mathbf{q})| + 1)$ percentile windowing, quantitative Bragg power signal-to-noise ratios (SNRs), apparent inverse-linewidth scales (189 nm UEM versus 264 nm thermionic TEM; filter-band CNR 35.0 versus 38.4), defect-masked $2\mathbf{q}_1$ harmonic phase-folding and quadratic bend-contour regressions ($A_2/A_1 = 0.101$, $\Delta\phi = +169.7°$, IWLS $p = 0.019$, OLS $p = 3.0 \times 10^{-5}$ across $N = 203$ tiles; Extended Data Fig. 1 and Supplementary Note 2) and single-image Thong autocorrelation statistics[65] were evaluated on unstretched linear Fourier spectra following 8% Tukey edge tapering and blind singular-value decomposition (SVD) principal-axis regression (Supplementary Note 1). Spatial-frequency self-consistency on the centered $840.4 \times 840.4$ $nm^2$ subfield of the raw 20 kHz, 90 s micrograph was evaluated via scintillator-decoupled neighbor-independent 4 × 4-superpixel split Fourier ring correlation (1-FRC; 0.875 nm per superpixel, ≥4 raw CMOS pixels = 0.88 nm sub-lattice separation)[66,67] using exact Fourier shift-theorem phase registration against the 1/2-bit and 1/7 thresholds[67] (isotropic 1/2-bit cutoff at 0.149 $nm^{-1}$ = 6.69 nm, 1/7 crossing at 4.77 nm), paired with empirical second-moment power-corrected[42] carrier-to-noise gating against a 5× off-axis-RMS threshold (CNR ≥ 5, analogous to the Rose benchmark[68]) and bright-field bend-contour contrast-transfer binning[69] across $N = 644$ unsaturated $32 \times 32$ $nm^2$ tiles (linear Gaussian anti-aliasing $\sigma = 0.39$ nm in Extended Data Fig. 2a display only).

## Bragg-filtered geometric phase analysis and forward-GPA phase-modulation modelling

Defect metrology on the 4,096 × 4,096 10 kHz UEM micrograph (0.2188 nm per pixel, 896.4 nm width; Fig. 2) was executed in Python (`generate_fig2_panels_a_to_c.py` and `run_gpa_fig2.py`)[29,70,71]. Orthogonal satellite centroids ($\mathbf{q}_A \equiv \mathbf{q}_1$ at 0.1057 $nm^{-1}$, $b_{vortex}$ = 9.46 nm; $\mathbf{q}_B$; $\Delta\theta$ = 89.1°) were refined by power-thresholded Bragg-peak centroid integration (≥35% of local peak power within 0.012 $nm^{-1}$) and isolated with isotropic raised-cosine apertures ($r_m$ = 0.050 $nm^{-1}$ for $|\mathbf{q} - \mathbf{q}_n| \leq r_m$),

$$W(\mathbf{q}) = \frac{1}{2}\left[1 + \cos\left(\pi|\mathbf{q} - \mathbf{q}_n| / r_m\right)\right] \tag{5}$$

and $W(\mathbf{q}) = 0$ for $|\mathbf{q} - \mathbf{q}_n| > r_m$, strictly excluding the direct beam and opposite Friedel reflection. Carrier-demodulated inverse Fourier transformation,

$$H_{\mathbf{q}_n}(\mathbf{r}) = 2\mathcal{F}^{-1}\{\tilde{I}(\mathbf{q})W(\mathbf{q})\}\exp(-i2\pi\mathbf{q}_n \cdot \mathbf{r}) \tag{6}$$

yielded local amplitude $A_{\mathbf{q}_n}(\mathbf{r}) = |H_{\mathbf{q}_n}(\mathbf{r})|$ and wrapped phase $\phi_{\mathbf{q}_n}(\mathbf{r}) \in [-\pi, \pi)$. Phase singularities inside the 89.7 × 89.7 $nm^2$ dislocation ROI were located via 2 × 2 image-plane plaquette circulation for the selected $\mathbf{q}_1$ = (−0.1050, +0.0124) $nm^{-1}$ Friedel satellite (reversing $\mathbf{q}_1$ or contour orientation inverts the sign while preserving $|w| = 1$), verifying $w = -1$ across $r$ = 8–16 nm contours (cross-verified within 3.83 nm on the un-filtered 32-bit raw .dm4 stack), and differentiated via central finite differences without branch-cut jumps using

$$\nabla\phi_{\mathbf{q}_1} = \mathrm{Im}\left[\left(\nabla H_{\mathbf{q}_1}\right) / H_{\mathbf{q}_1}\right] \tag{7}$$

where $|H_{\mathbf{q}_1}(\mathbf{r})| > 0$, giving the mesoscale vortex-lattice normal strain $\varepsilon_{xx}^{\mathrm{vortex}}(\mathbf{r}) = -(2\pi|\mathbf{q}_1|)^{-1}\nabla\phi_{\mathbf{q}_1} \cdot \hat{\mathbf{q}}_1$. Core-flanking $2^{nd}$- and $98^{th}$-percentile filtered modulation strains within $R \leq 15$ nm were audited across 15–30% amplitude exclusion cutoffs (20% nominal), and cross-boundary envelopes across the 89.1° wall (24-nm-wide orthogonal strip) were fitted to a hyperbolic tangent profile to extract $w_{DW} = 2L\ \mathrm{arctanh}(0.8)$. Full-frame intrinsic resampling (+6.8° tube tilt removed, 0% boundary clamping), empirical defect-free median-absolute-deviation (MAD) modulation-strain fluctuation calibration ($\sigma_{bg}$ = 2.68%, $2\sigma_{bg}$ = 5.4% across $1.20 \times 10^5$ $nm^2$) and 2D phenomenological scalar phase-modulation forward-GPA benchmarking—generating synthetic 1,024 × 1,024 (224.1 × 224.1 $nm^2$, 15% 2D Tukey boundary taper) cosine-modulated micrographs $I_{syn}(\mathbf{r}) = I_0 + \Delta I \cos[2\pi(\xi_\perp - u_\perp)/b]$ at exact experimental $\mathbf{q}_1$ and applying the same $r_m$ = 0.050 $nm^{-1}$ filter, demodulation, explicit 20% core-amplitude exclusion mask (0–25% cutoff shift ≤0.033) and $A = \Delta\xi_\perp/|\xi_\parallel|_{max}$ contour extraction—across isotropic Volterra ($\nu = 0.30$)[32,72,73], linearized de Gennes–Pershan and antisymmetric nonlinear Brener–Marchenko smectic ($\lambda/b \in [0.15, 2.00]$; 8–15% closed-contour optimum $\lambda_{eff} = 0.85b$ = 8.0 nm, 6–12% optimum $1.10b$ = 10.4 nm; nonlinear $\lambda = 0.15b$ flares at $A_{comp}$ = 1.87–1.95 and $A_{tens}$ = 2.35–2.62, mean 2.15–2.24, while matching linearized smectic aspect ratios within ≤0.022 across $\lambda$ = 0.80–1.35$b$)[33,34] and computed isotropic harmonic ($A$ = 0.99–1.00) dislocation fields (`run_si_lobe_elasticity.py`) are detailed in Supplementary Note 3.

## Photoinduced melting, steady-state fluence resilience and 300-frame gigashot reconstruction

For the $F$ = 0.75 mJ $cm^{-2}$ pre-/post-pump pair (−65 ps and +20 ps, 16-bit 3,696 × 3,696 px parent frames at 0.2188 nm per pixel; Fig. 3, `run_melting_fig3.py`), >4.4$\sigma$ 3 × 3 MAD hot-pixel despiking was applied across the centered 766.8 × 766.8 $nm^2$ (3,504 × 3,504 px) subfield, with integer inter-delay registration (+14.5, +16.3 nm; 21.9 nm radial, $I_0$ $r$ = 0.994 → 0.996) aligning matched tiles. Gaussian low-pass backgrounds $I_0(\mathbf{r})$ ($\sigma$ = 18.0 nm) were separated prior to Hann-windowed 2D FFTs normalized to the off-axis high-$q$ reference median (0.150–0.220 $nm^{-1}$; mean/median = 1.43–1.44), while reciprocal-space above-background diffraction-peak power quenching (peak bin and ±12° sectors across 0.090–0.116 $nm^{-1}$, both normalized and unnormalized) subtracted the matched same-ring off-axis mean ($|\theta - \theta_{A,B}|$ > 22°, $N$ = 46 bins, Welch two-sample off-axis bound). Raised-cosine demodulated envelopes ($r_m$ = 0.038 $nm^{-1}$) were calibrated empirically against +45° azimuthal noise-power controls $P_{bg}$ on the same $|\mathbf{q}|$ ring. Alongside unselected all-interior unclamped excess power $\langle |H_{\mathbf{q}_\alpha}|^2 - P_{\text{bg}} \rangle$, pre-pump top-15% core amplitudes within the 16-bit dynamic-range selection window ($64 < I < 65,470$, 89.9% dual-frame coverage) used two-quadrature Rician power subtraction[42], $A_{\alpha,\text{deb}} = \max(0, |H_{\mathbf{q}_\alpha}|^2 - P_{\text{bg}})^{1/2}$, whereas joint two-variant maps and $32 \times 32$ $\text{nm}^2$ tiles (evaluated across six $I_0$ strata, $N_{\text{pre}} = 474$, $N_{\text{post}} = 426$, and across $N = 420$ spatially matched tile pairs) applied four-quadrature second-moment power subtraction after Gaussian smoothing ($\sigma_{\text{env}} = 6.0$ nm) or tile averaging $\langle \cdot \rangle_\sigma$ to reduce (though not eliminate near zero SNR) square-root and clamping bias:

$$A_{\text{tot}}(\mathbf{r}) = \sqrt{\max\left(0, \left\langle \left|H_{\mathbf{q}_{\text{A}}}\right|^2 + \left|H_{\mathbf{q}_{\text{B}}}\right|^2 - 2P_{\text{bg}} \right\rangle_\sigma \right)} \tag{8}$$

For the CNN-free $t = -100$ ps fluence series (0.075, 0.30 and 0.60 mJ $\text{cm}^{-2}$, 14-frame integer-aligned raw 32-bit `.dm4` stacks, $4,096 \times 4,096$ px at 0.2188 nm per pixel; Fig. 4, `generate_fig4_fluence_resilience-v2.py`), linear 4-quadrant CMOS offset leveling, Hermitian radial-ring-matched Rayleigh axial speckle clamping across $q_{x,y} = 0$ (preserving natural background speckle across the axes and exact 1.0000 passband gain across both Bragg disks) and sub-pixel centroid tracking of the lower-central fiducial nanoparticle (integer shifts of (0, 0), (+40, −297) and (+28, −115) px; fiducial integer-rounding residual $\leq 0.09$ nm radial; independent fiducial-masked specimen cross-correlation 0.29–1.08 nm) defined an uninterpolated $3,724 \times 3,724$ px ($815.0 \times 815.0$ $\text{nm}^2$) common subfield, yielding $I_0$-decoupled contrasts $M_\alpha = 100\% \times A_{\alpha,\text{deb}}/I_0$ (uncertainties from non-overlapping $64 \times 64$ $\text{nm}^2$ 2D spatial block bootstrap, $N = 144$ blocks, $B = 2,000$), off-axis-RMS-normalized amplitudes $A_{\alpha,\text{deb}}/\sigma_{\text{off}}$, operational/active/gated domain shares and resolution-gated domain-boundary contours ($A_{\text{min}} = 1/r_m^2 = 692.5$ $\text{nm}^2$, peak $A_{\text{A,deb}}/\sigma_{\text{off}} \geq 2.5$; demodulation HWHM ~14 nm, KD-tree symmetric nearest-contour interior median offsets 4.21–6.13 nm, IQR 5.1–7.5 nm, domain IoU = 0.80–0.84; passive 2D Wiener display filter in Fig. 4a–c only).

For the CNN-free gigashot endurance series at 0.20 mJ $\text{cm}^{-2}$ (physical delay $t = -2.5$ ps via plasma lensing, stage coordinate tag −1,585.0 ps, filename `-1555ps`; unified 0.2188 nm per pixel across all 300/300 frames; Fig. 5, `run_gigashot_fig5.py`), non-fallback decoding of Gatan DM4 Tag 65027 OS `FILETIME` and exposure headers across all 300 un-denoised 8-bit gain-normalized (`R = G = B`) $4,096 \times 4,096$ exposures—cross-audited against all 300 paired raw 32-bit `.dm4` exposures (mean 3.87 $e^-$ per pixel per frame, ~99.8% unclipped dynamic range, mean $8 \times 8$-binned Pearson $r = 0.9843$; `Fig5_DM4_Metadata_and_Linearity_Audit.csv`)—verified 200.0 min open-detector integration ($300 \times 40.0$ s) plus inter-frame CMOS readout gaps spanning 399.3 min at uniform 20.00 min group intervals ($4.79 \times 10^9$ pulses delivered by the continuously unshuttered 200 kHz pump beamline; $2.40 \times 10^9$ during open-detector integration). Sub-frames were cleaned of $>4.4\sigma$ hot-pixel spikes and horizontal CMOS row offsets, aligned within 15-sub-frame (10 min) groups via $4 \times 4$-binned bandpass FFT cross-correlation without spline interpolation (zero integer pixel shifts; 0.03 nm intra-group centroid spread r.m.s.; 0.12 nm net 400-min translation, 0.16 nm maximum excursion), averaged into 20 15-sub-frame exposures across an $885.9 \times 885.9$ $\text{nm}^2$ ($4,048 \times 4,048$ px) common subfield, filtered of OneView quadrant row flicker via Hermitian radial-ring-matched Rayleigh axial speckle clamping ($|q_x| < 0.010$ $\text{nm}^{-1}$, 0.0088–0.0102 $\text{nm}^{-1}$ taper, $|q_y| \geq 0.022$ $\text{nm}^{-1}$, preserving natural background speckle across $q_x = 0$ and exact 1.0000 passband gain across 100% of both $r_m = 0.020$ $\text{nm}^{-1}$ Bragg disks), co-registered across the 20 group averages via 2-parameter rigid sub-nanometer Bragg-carrier phase locking and demodulated with $|q_x|$-matched mirror noise-power debiasing at $(-q_x, +q_y)$ (~33 nm HWHM; disjoint Frames #7–20 $r = 0.830 \pm 0.086$ against initial Frames #1–6; persistent two-beam band pixel agreement 95.1–97.6% and unbroken $M_{\text{B}} = M_{\text{A}}$ A–B domain-wall KD-tree median offsets of 4.3, 35.5 and 34.5 nm across equal-dose 60-min blocks Frames #1–6, #8–13 and #15–20 [270/300 exposures], benchmarked against an empirical in-band Fourier Monte Carlo 90% stationary shot-noise localization band with 16.2 nm stationary noise median; full three-block active-union agreement 90.5–94.8%, closed-island contour offsets 26.4, 8.9 and 26.4 nm including outer bend-contour visibility shifts). Lag-2 Newey–West autocorrelation-robust 95% confidence intervals were regressed on exact DM4 hardware pulse counts for clipped $A_{\text{tot}}$ ($-0.26 \pm 0.55\%$ per $10^9$ pulses, [−6.5%, +4.0%]), single-frame +45° off-axis-floor-debiased $A_{\text{tot,deb}}$ ($C_{\mathrm{bg}} = 796.0$; $-0.43 \pm 0.89\%$, $[-10.6\%, +6.5\%]$) and $|q_x|$-mirror-debiased $M_{\mathrm{tot}}$ ($-0.59 \pm 0.61\%$, $[-10.2\%, +4.5\%]$) prior to per-block 2D adaptive Wiener display rendering (`--no-display-filter`; Supplementary Note 5).

### Computational and AI-assisted workflow

During the preparation of this work, the authors used Google Gemini (predominantly Gemini 4 Carbon, within the Google Antigravity development environment) to assist in developing, optimizing and executing the deterministic Python analysis and Matplotlib figure-generation scripts (Code availability), auditing cross-file consistency, and assisting in structuring, editing, and formatting manuscript, Supplementary Information, and supporting text based on the authors’ experimental analyses and scientific interpretations. Undermind (Undermind.ai) was used to assist with literature discovery and claim stress testing. All reported quantitative metrics, statistical tests and plotted curves are computed deterministically by the analysis scripts rather than language-model inference, and no generative AI tools were used to synthesize, alter or fabricate experimental images or primary data. All code, analyses, citations and text are reviewed and verified by the authors, who assume full responsibility for the work.

## Data availability

The lossless 16-bit and raw 32-bit float electron microscopy micrographs, 300-frame gigashot archives and raw detector linearity audit, extracted reciprocal- and real-space datasets, dislocation lobe-morphology benchmarks and 20-frame gigashot endurance tables underlying Figs. 1–5 and Extended Data Figs. 1–3 will be made openly available in the Data Repository for the University of Minnesota (DRUM) upon publication and are available from the corresponding authors upon reasonable request.

## Code availability

All nine deterministic standalone Python analysis and figure-generation scripts supporting this study—pulsed UEM versus thermionic TEM benchmarking (generate_fig1_panels_b_to_e.py), rapid 20 kHz UEM quality, 1-FRC and bend-contour contrast-transfer auditing (generate_fig_s1_20khz_audit.py), defect/domain-wall ROI magnification and programmatic vector-schematic rendering (generate_fig2_panels_a_to_c.py), Bragg-filtered geometric phase analysis (run_gpa_fig2.py), intrinsic dislocation-lobe morphology and forward-GPA phase-modulation modelling (run_si_lobe_elasticity.py), the $2\mathbf{q}_1$ harmonic spatial-demodulation audit (analyze_fig1b_020_peak.py), pre-/post-pump contrast-quenching and phase-memory auditing (run_melting_fig3.py), multi-fluence pre-pump contrast and boundary-contour auditing (generate_fig4_fluence_resilience-v2.py) and 300-frame streaming gigashot reconstruction (run_gigashot_fig5.py)—(documented in Supplementary Note 6) will be archived openly in the Data Repository for the University of Minnesota (DRUM) upon publication and are available from the corresponding authors upon reasonable request.

## Acknowledgements

This material is based on work supported by the US Department of Energy, Office of Science, Office of Basic Energy Sciences under Award No. DE-SC0023708. A.Z. acknowledges support from the Miller Institute for Basic Research in Science and the National Science Foundation (NSF-DMR 2247363) (data acquisition). M.W.Z. acknowledges funding from the US Department of Energy, Office of Science, Office of Basic Energy Sciences under Award No. DE-SC0024123, the Rose Hills Foundation, the Camille and Henry Dreyfus Foundation and the Hellman Foundation.

## Author contributions

J.C. contributed to data curation, formal analysis, investigation, methodology, software, validation, visualization and writing—original draft. A.Z. contributed to conceptualization, investigation, validation and writing—review and editing. S.-C.L. contributed to formal analysis, validation and writing—review and editing. S.A.S. contributed to formal analysis, visualization and writing—original draft. S.D. contributed to investigation (epitaxial superlattice synthesis, sacrificial-layer lift-off and specimen characterization), resources and writing—review and editing. R.R. contributed to supervision, resources and specimen design. M.W.Z. contributed to conceptualization, funding acquisition, project administration, resources, supervision, validation and writing—review and editing. D.J.F. contributed to conceptualization, data curation, formal analysis, funding acquisition, methodology, project administration, resources, software, supervision, validation, visualization, writing—original draft and writing—review and editing.

## Competing interests

The authors declare no competing interests.

## Additional information

**Supplementary information** Supplementary Notes 1–6 and Supplementary References are included in this preprint immediately following Extended Data Figs. 1–3.

**Correspondence and requests for materials** should be addressed to Michael W. Zuerch or David J. Flannigan.

# Extended Data

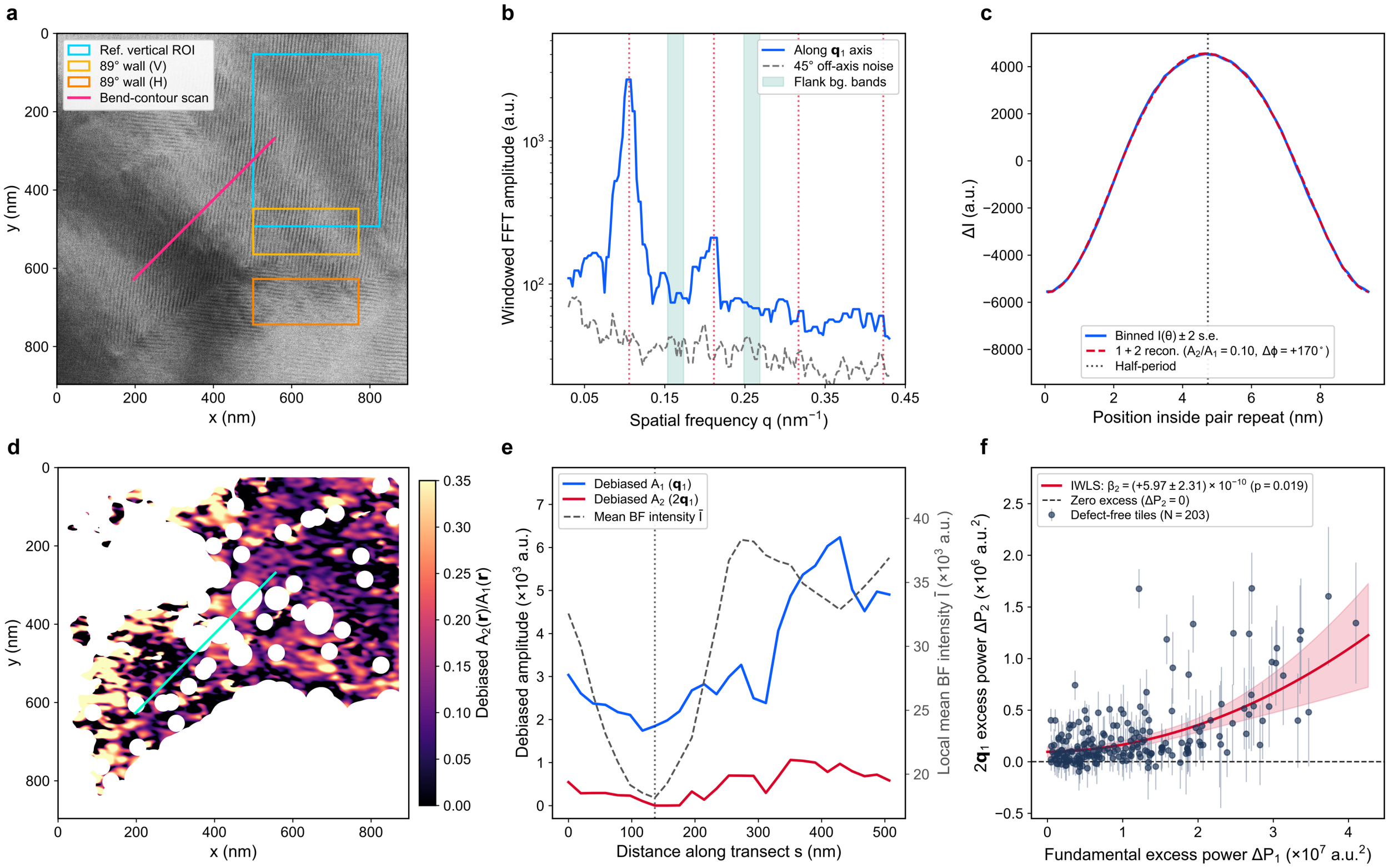

**Extended Data Fig. 1 | Defect-masked spatial-demodulation audit of the $2\mathbf{q}_1$ (0.211 $\mathbf{nm^{-1}}$) FFT peak in plan-view bright-field UEM. a**, Calibrated 4,096 × 4,096 16-bit bright-field UEM stack (896.4 × 896.4 $nm^2$, 0.2188 nm per pixel; $[PTO_{16}/STO_{16}]_5$ on 10-nm-thick $Si_3N_4$, Fig. 1b) indicating the reference vertical-stripe ROI (cyan), paired ~89° domain-wall ROIs (gold/orange) and diagonal bend-contour scan path (magenta). **b**, Windowed 1D spectral slice along $\mathbf{q}_1$ versus a 45° off-axis noise control, marking harmonic positions $n\mathbf{q}_1$ ($n = 1–4$, red dotted lines) and Parseval-matched $1.55\mathbf{q}_1$ and $2.45\mathbf{q}_1$ radial-flank continuum bands (shaded teal). **c**, Geometric-phase-folded intensity profile $I(\theta)$ across a single 9.47 nm vortex-pair repeat (± 2 s.e.m.) overlaid with its consistent two-harmonic Fourier reconstruction ($A_2/A_1 = 0.101$, $\Delta\phi = +170°$), resolving a single bright maximum and dark minimum per pair. **d**, Spatial map of debiased $A_2(\mathbf{r})/A_1(\mathbf{r})$ across vertical-stripe interiors after buffering dislocation cores (22 nm white circular masks) and ferroelastic boundaries (28 nm). **e**, Ribbon-demodulated amplitudes $A_1$ and $A_2$ alongside local mean intensity $I$ across the dark diagonal bend contour, where $A_2$ drops to the radial-flank background floor inside the contour trough (signed $\Delta P_2 = (-9.2 \pm 12.9) \times 10^3$ a.u.$^2$; rooted $A_2 = 0.000$). **f**, Iteratively reweighted least-squares (IWLS) quadratic regression of unbiased signed excess power $\Delta P_2$ versus $\Delta P_1$ across $N = 203$ defect-free interior tiles ($\pm 1\sigma$ fitted-variance error bars; 95% confidence band in red), yielding positive quadratic curvature $\beta_2 = (+5.97 \pm 2.31_{HC3}) \times 10^{-10}$ a.u.$^{-2}$ ($F_{1,200} = 5.58$, $p = 0.019$; unweighted OLS $p = 3.0 \times 10^{-5}$; corroborated on the un-filtered 32-bit raw stack in Supplementary Note 2).

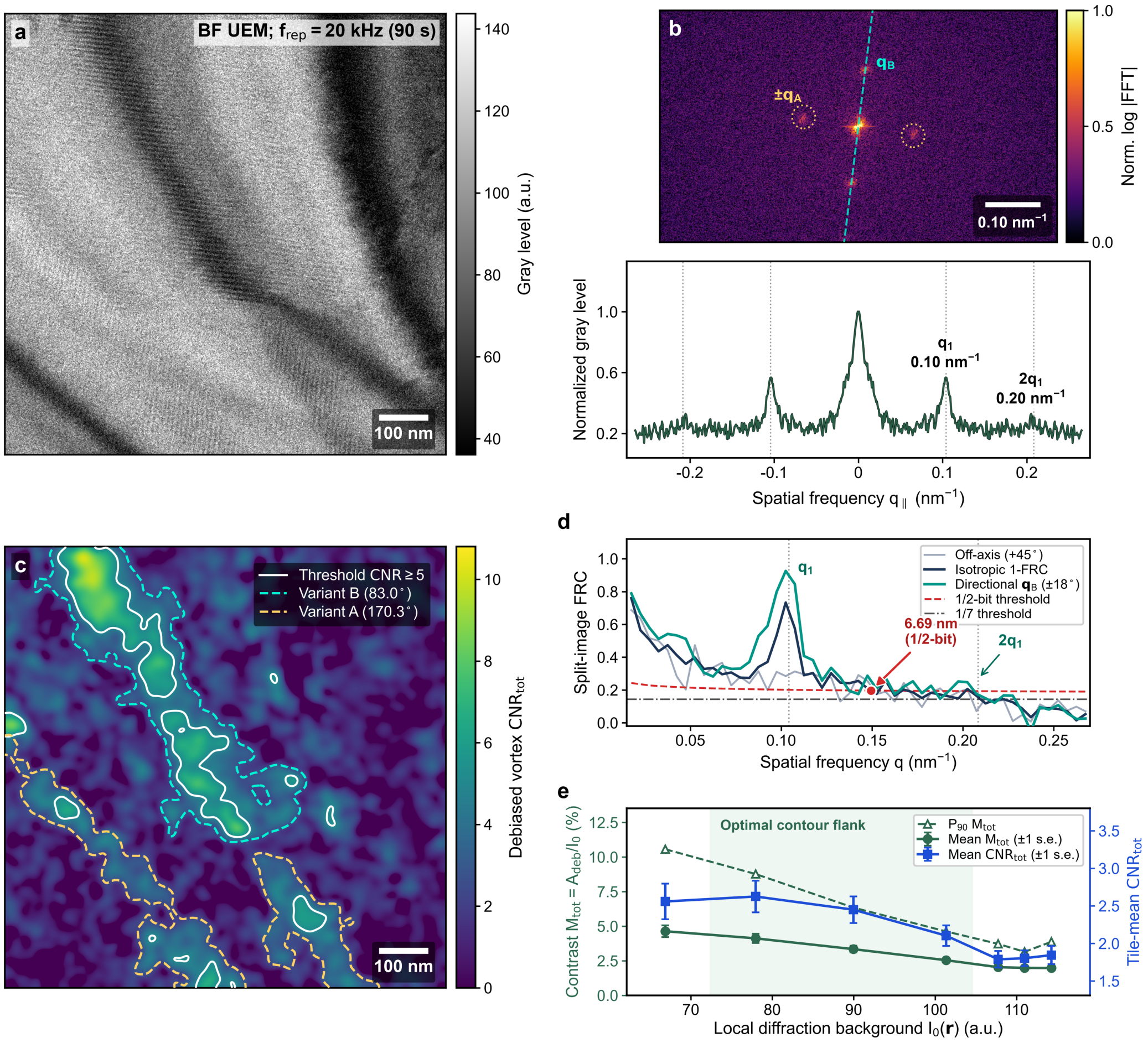

**Extended Data Fig. 2 | Rapid-acquisition (90 s) raw bright-field UEM, split-image 1-FRC analysis and bend-contour contrast transfer in $[PTO_{16}/STO_{16}]_5$ membrane on 10-nm-thick $Si_3N_4$.** **a**, Dark-subtracted raw 32-bit bright-field UEM micrograph ($896.4 \times 896.4$ $nm^2$, 0.2188 nm per pixel) acquired at $f_{rep}$ = 20 kHz with a single 90 s exposure ($1.80 \times 10^6$ packets; 1.70 $e^-$ per pixel, ~16 $e^-$ per packet; 50,000×, unpumped; $\sigma$ = 0.39 nm display smoothing in **a**, unsmoothed metrics in **b–e**; scale bar, 100 nm). **b**, Whole-image 2D FFT of **a** (inferno log-amplitude scale; reciprocal scale bar, 0.10 $nm^{-1}$) showing dominant Variant B ($\mathbf{q}_B$, $\theta_B = 82.99°$, cyan dashed) and orthogonal Variant A satellites ($\pm\mathbf{q}_A$, $\theta_A = 170.25°$, $\Delta\theta = 87.26°$, gold circles; top) and unit-normalized radial profile along $q_{\parallel}$ ($\mathbf{q}_B$) resolving $|\mathbf{q}_1| \approx 0.104$ $nm^{-1}$ ($L_B$ = 9.60 nm) and $2\mathbf{q}_1$ ($+8.47\sigma$, bottom). **c**, Quadrature-debiased carrier-to-noise map $CNR_{tot}(\mathbf{r})$ ($r_m$ = 0.038 $nm^{-1}$, $\sigma_{env}$ = 6.0 nm; scale bar, 100 nm) with Variant B (21.5%, cyan dashed) and Variant A (9.4%, gold dashed) footprints and 5× off-axis-RMS Rose contours ($CNR_{tot} \geq 5.0$, solid white; 6.78% of interior, peaking at 10.18). **d**, Scintillator-decoupled 4 × 4-superpixel split Fourier ring correlation (1-FRC) across the centered $840.4 \times 840.4$ $nm^2$ raw subfield comparing isotropic 1-FRC (navy), directional $\mathbf{q}_B$ sector FRC (±18°, teal; dFRC = 0.926 at $\mathbf{q}_1$ and 0.252 at $2\mathbf{q}_1$) and +45° off-axis FRC (slate, 0.285) against isotropic 1/2-bit (6.69 nm) and 1/7 (4.77 nm) thresholds. **e**, Bend-contour contrast transfer across $N = 644$ unsaturated $32 \times 32$ $nm^2$ tiles, plotting decoupled modulation $M_{tot} = 100\% \times A_{tot,deb}/I_0$ (left axis: $90^{th}$-percentile envelope, triangles; binned mean ± 1 s.e.m., green circles) and tile-mean $CNR_{tot}$ (± 1 s.e.m., right axis, blue squares) versus $I_0(\mathbf{r})$, highlighting the intermediate-intensity contour flank ($I_0 \approx 72–102$ a.u.).

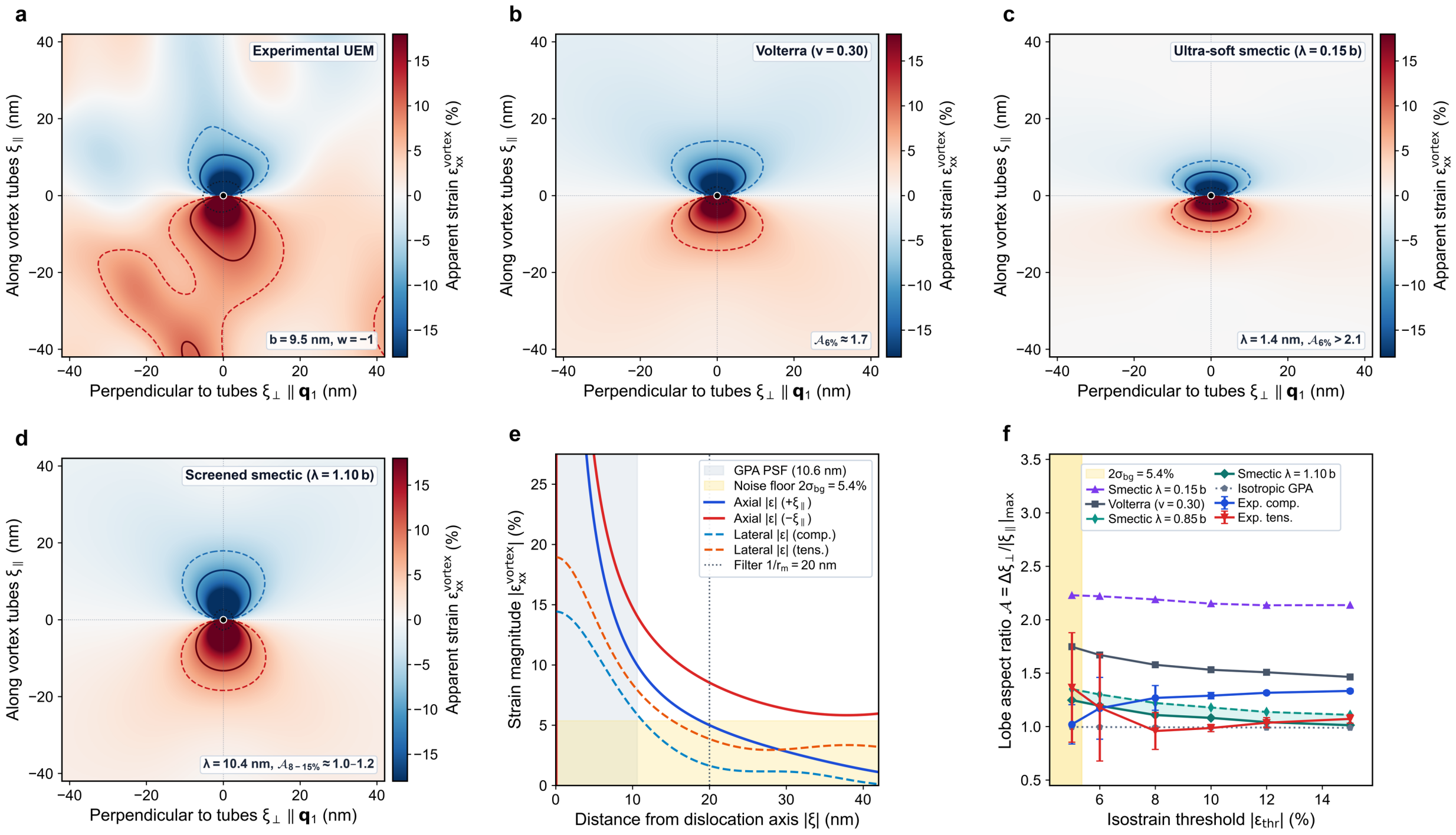

**Extended Data Fig. 3 | Intrinsic-frame dislocation-lobe morphology and forward-GPA phase-modulation benchmark for the polar-vortex dislocation in Fig. 2b,d,e.** **a–d**, Apparent mesoscale vortex normal strain maps $\varepsilon_{xx}^{\text{vortex}}(\xi_\perp, \xi_\parallel)$ resampled into the orthonormal intrinsic frame ($\xi_\perp \parallel \mathbf{q}_1$ perpendicular to vortex tubes, $\xi_\parallel$ along tubes; $\pm 18\%$ colour scale) for the experimental UEM dislocation ($+6.8°$ tilt removed; $b = 9.5$ nm, $w = -1$, **a**), a forward-GPA isotropic Volterra dislocation ($\nu = 0.30$, **b**), a linearized small-$\lambda$ smectic benchmark ($\lambda = 0.15b = 1.4$ nm, **c**) and the 6–12% screened smectic match ($\lambda = 1.10b = 10.4$ nm; 8–15% closed-contour match $0.85b = 8.0$ nm, **d**). Dashed and solid contours mark $\pm 6\%$ and $\pm 10\%$ isostrain levels (blue, compressive; red, tensile), dotted black contours bound the enforced 20% core-amplitude exclusion mask ($|H_{\mathbf{q}_1}| \leq 0.20 \max|H_{\mathbf{q}_1}|$) and central circles mark the $2\pi$ singularity. **e**, Experimental directional strain decay $|\varepsilon_{xx}^{\text{vortex}}|$ along $\pm\xi_\parallel$ (solid) versus laterally at $\xi_\parallel = \pm 7.5$ nm (dashed), alongside the GPA PSF HWHM (10.6 nm, grey), $1/r_m = 20$ nm scale (dotted) and empirical background fluctuation floor ($2\sigma_{\text{bg}} = 5.4\%$, yellow). **f**, Lobe aspect ratio $A = \Delta\xi_\perp/|\xi_\parallel|_{\text{max}}$ across $|\varepsilon_{\text{thr}}| = 5–15\%$ comparing experimental compressive (blue) and tensile (red) lobes (bars denote $\pm\sigma_{\text{bg}}$ threshold sensitivity) against forward-GPA Volterra, $0.15b$ smectic, the $0.85–1.10b$ smectic sensitivity bracket (teal shading) and computed isotropic harmonic benchmarks (Methods and Supplementary Note 3).

## Supplementary Information

# Deterministic real-space phase recovery and gigashot optical endurance of polar vortices

Jialiang Chen[1], Alfred Zong[2,3], Sheng-Chih Lin[4], Swarit Ahmed Shadman[1], Sujit Das[5], Ramamoorthy Ramesh[6,7,8], Michael W. Zuerch[4,8,*] & David J. Flannigan[1,†]

[1]Department of Chemical Engineering and Materials Science, University of Minnesota, Minneapolis, MN, USA.
[2]Department of Physics and Department of Applied Physics, Stanford University, Stanford, CA, USA.
[3]Stanford Institute for Materials and Energy Sciences, SLAC National Accelerator Laboratory, Menlo Park, CA, USA.
[4]Department of Chemistry, University of California, Berkeley, CA, USA.
[5]Materials Research Centre, Indian Institute of Science, Bengaluru, India.
[6]Department of Materials Science and Engineering, University of California, Berkeley, CA, USA.
[7]Department of Physics, University of California, Berkeley, CA, USA.
[8]Materials Sciences Division, Lawrence Berkeley National Laboratory, Berkeley, CA, USA.
[*,†]Corresponding authors. e-mail: mwz@berkeley.edu; flan0076@umn.edu

## Contents

## Supplementary Note 1 | Quantitative image-quality audit of 10 kHz pulsed BF-UEM, thermionic BF-TEM and rapid 20 kHz (90 s) BF-UEM

To compare un-denoised pulsed-beam bright-field UEM (10 kHz, 15 × 40 s = 10 min, $6.0 \times 10^6$ packets; ~130 $e^-$ per packet on the detector = 0.125 $e^-$ per pixel per frame) with raw 4.0 s conventional thermionic bright-field TEM on freestanding $[PTO_{16}/STO_{16}]_5$ (~65 nm oxide stack comprising five repeats of 16-unit-cell $PbTiO_3/SrTiO_3$ bilayers grown via RHEED-assisted PLD on a 10-nm-thick $La_{0.7}Sr_{0.3}MnO_3$ epitaxial lift-off sacrificial layer on single-crystalline $SrTiO_3$ (001) substrates, released via selective wet etching and transferred onto 10-nm-thick $Si_3N_4$ TEM windows) polar-vortex membranes[1–3] under identical numerical calibration and Fourier demodulation, both full-sensor 4,096 × 4,096 micrographs (`Fig1b_UEM_10kHz_15x40s_Stacked_16bit.tif` and raw 32-bit float `Fig1d_TEM_4s_RawDM3_32bit.tif`; Fig. 1b,d; note that bright-field fringe amplitude depends on local diffraction orientation and periodic bright-field contrast alone does not directly measure vector polarization) were analyzed directly at the unified Gatan OneView hardware scale of 0.218838 nm per pixel (15 μm physical pixel pitch divided by `Microscope Info/Actual Magnification` = 68,543.71×, giving an 896.36 × 896.36 $nm^2$ field of view with zero burned-in scale-bar overlays and 0.00% intensity clipping). Raw 32-bit OneView frames apply 4-quadrant CMOS scalar and inter-quadrant seam-band leveling, $>4.4\sigma$ 3 × 3 MAD hot-pixel despiking and ring-matched Rayleigh axial spike clamping ($|q_{x,y}| \leq 1.5–2.5\ \Delta q$ for $|\mathbf{q}| \geq 0.024–0.030\ \text{nm}^{-1}$, preserving natural off-axis speckle variance across $q_{x,y} = 0$ without global row/column mean subtraction). While display 2D FFTs (Fig. 1c,e) apply $\log_{10}(|F(\mathbf{q})| + 1)$ compression stretched onto [0, 1] between the $8^{th}$ percentile across $0.015 \leq |\mathbf{q}| \leq 0.32\ \text{nm}^{-1}$ and the $99.97^{th}$ percentile within $|\mathbf{q}| \leq 0.25\ \text{nm}^{-1}$, all quantitative metrics were computed strictly on the unstretched linear Fourier power spectrum $|F(\mathbf{q})|^2$ and complex transform.

Unseeded azimuthal harmonic scanning followed by balanced SVD orthogonal regression across $\pm\mathbf{q}_1$ and $\pm 2\mathbf{q}_1$ recovered dominant stripe orientations of $\theta = 173.15°$ (3.022 rad, collinear $R^2 = 0.9963$) for UEM and $\theta = 82.82°$ (1.446 rad, $R^2 = 0.9972$) for TEM. In reciprocal space, pulsed UEM and thermionic TEM resolve fundamental peaks at $|\mathbf{q}_1| = 0.106 \pm 0.002$ and $0.103 \pm 0.002\ \text{nm}^{-1}$ ($L_1 = 9.43$ and 9.71 nm) with off-axis background-normalized linear Bragg power signal-to-noise ratios (SNRs; peak-to-median power ratios relative to >22° off-axis annuli across $0.85–1.15|\mathbf{q}_1|$) of 1,709.4 and 3,171.6 (UEM/TEM ratio 0.54×), discrete slab-profile $\mathbf{q}_1$ FWHMs (evaluated after 8% Tukey tapering above the $15^{th}$-percentile local baseline) of $0.0053 \pm 0.0008$ and $0.0038 \pm 0.0008\ \text{nm}^{-1}$ (apparent inverse-linewidth scales 1/FWHM of 188.7 and 264.2 nm, ratio 0.71×), and second-harmonic peaks at $|2\mathbf{q}_1| = 0.212 \pm 0.005$ and $0.204 \pm 0.004\ \text{nm}^{-1}$ with peak-to-median linear power SNRs of 41.7 and 199.1 and signed disk-excess root-ratios $A_{2\mathbf{q}_1}/A_{\mathbf{q}_1}$ (at exact $2\mathbf{q}_1$, $r = 0.015\ \text{nm}^{-1}$) of 0.154 and 0.278 (0.172 and 0.297 under pixel-wise zero-clipped integration), respectively. Normalizing quadrature-noise-debiased[4] two-variant real-space modulation $A_{\text{tot}}(\mathbf{r})$ by the local low-pass background $I_0(\mathbf{r})$ across bright domain interiors yields median vortex fringe visibilities of 8.19% (UEM) and 2.97% (TEM) ($90^{th}$-percentile domain-core modulations of 17.20% and 7.31%, reflecting local bend-contour orientation), relative full-band high-$q$ noise floors $\sigma_{\text{HF}}/\langle I \rangle$ of 49.50% and 19.29%, full-band $\text{CNR}_{\mathbf{q}_1}$ of 0.35 and 0.39, filter-band carrier-to-noise ratios ($P_{90}/\sigma_{\text{band}}$) of 34.96 and 38.35 (0.91×), and nearest-lag Thong autocorrelation statistics[5] of 24.20 and 1.43 (reflecting scintillator PSF and ImageJ 16-bit stack pre-conditioning in UEM versus single-shot raw TEM). Dual-track evaluation directly on the companion un-filtered 32-bit float raw `.dm4` 15-frame arithmetic mean (`Fig1b_UEM_10kHz_15x40s_RawDM4_Mean_32bit.tif`, 6.82 ADU = 0.125 $e^-$ per pixel per frame, 0.00 px intra-stack drift) independently recovers $\theta = 172.49°$ ($R^2 = 0.9911$), $|\mathbf{q}_1| = 0.1060\ \mathrm{nm}^{-1}$ ($L = 9.43$ nm), linear Bragg SNRs of 69.7 at $\mathbf{q}_1$ and 10.4 at $2\mathbf{q}_1$, signed $A_{2\mathbf{q}_1}/A_{\mathbf{q}_1} = 0.115$ and filter-band CNR = 4.95.

To evaluate electron-budget efficiency in the rapid-acquisition 20 kHz regime (Extended Data Fig. 2), the hardware dark-subtracted unpumped raw 32-bit float 4,096 × 4,096 bright-field UEM exposure of $[\mathrm{PTO}_{16}/\mathrm{STO}_{16}]_5$ on 10-nm-thick $\mathrm{Si}_3\mathrm{N}_4$ (`EDFig2_UEM_20kHz_90s_RawDM3_32bit.tif`; 90 s single-frame exposure minus paired 90 s camera dark reference = $1.80 \times 10^6$ packets, 92.8 ADU mean = 1.70 $e^-$ per pixel, ~16 $e^-$ per packet recorded on the sensor, i.e., 3.33× fewer packets and 6.67× shorter exposure than Fig. 1b; 0.218838 nm per pixel, $896.36 \times 896.36\ \mathrm{nm}^2$, 0.00% clipping, 8 × 8 block-seam ratio 0.9994) was processed identically (`generate_fig_s1_20khz_audit.py`). Blind SVD regression resolved two orthogonal ferroelastic variants ($\Delta\theta = 87.26°$): dominant Variant B ($\theta_\mathrm{B} = 82.99° = 1.448$ rad, $R^2 = 0.9928$, $|\mathbf{q}_{1,\mathrm{B}}| = 0.104 \pm 0.002\ \mathrm{nm}^{-1}$, $L_\mathrm{B} = 9.60$ nm, peak-to-median linear Bragg power SNR = 264.4, azimuthal ring SNR = 60.8×, discrete radial FWHM = $0.0045 \pm 0.0008\ \mathrm{nm}^{-1}$, apparent inverse-linewidth scale $\xi_\mathrm{B} = 220.1$ nm) with second-harmonic centroid $|2\mathbf{q}_{1,\mathrm{B}}| = 0.198\ \mathrm{nm}^{-1}$ and peak-to-median linear power SNR = 13.0 (13.2 at exact $2|\mathbf{q}_{1,\mathrm{B}}|$, $+8.47\sigma$ empirical disk-integrated excess across 10 strictly disjoint $r = 0.015\ \mathrm{nm}^{-1}$ off-axis control disks; $+8.21\sigma$ when locking $\theta_\mathrm{B}$ solely on $\pm\mathbf{q}_1$, nominal pixel $t = +10.40\sigma$, signed-excess root-ratio $A_{2\mathbf{q}_1}/A_{\mathbf{q}_1} = 0.244$); and secondary Variant A ($\theta_\mathrm{A} = 170.25°$, $L_\mathrm{A} = 9.94$ nm, linear Bragg power SNR = 45.9, azimuthal SNR = 4.4×). Raw single-frame nearest-lag Thong autocorrelation[5] is 1.64, reflecting the ~3-pixel OneView phosphor-scintillator PSF.

To step cleanly beyond short-range (~3 raw-pixel) phosphor-scintillator PSF coupling across adjacent 0.2188 nm CMOS pixels, split-image 1-FRC spatial-frequency consistency on the centered $840.4 \times 840.4\ \mathrm{nm}^2$ raw subfield was evaluated on non-overlapping 4 × 4-binned superpixels ($\Delta x_\mathrm{eff} = 0.8754$ nm per superpixel, sub-lattice Nyquist $1/(4\Delta x_\mathrm{eff}) = 0.286\ \mathrm{nm}^{-1}$; 0% shared raw CMOS pixels and ≥4 raw pixels = 0.88 nm separation between diagonal sub-lattices, preceded only by neighbor-independent 4-quadrant scalar pedestal leveling and outlier clamping)[6,7] using exact Fourier shift-theorem phase registration against the 1/2-bit and 1/7 thresholds[7] (Extended Data Fig. 2d). Isotropic full-ring 1-FRC reaches 0.733 at $\mathbf{q}_1$, crossing the 1/2-bit cutoff at $0.149\ \mathrm{nm}^{-1}$ (6.69 nm) and 1/7 at $0.210\ \mathrm{nm}^{-1}$ (4.77 nm), while ±18° directional sector FRC along $\mathbf{q}_\mathrm{B}$ reaches 0.926 at $\mathbf{q}_1$ and rebounds above 1/2-bit to 0.252 across the $2\mathbf{q}_1$ window (versus 0.285 at $\mathbf{q}_1$ and <0.07 above $0.24\ \mathrm{nm}^{-1}$ along the +45° off-axis control sector). Reflection-padded raised-cosine demodulation ($r_m = 0.038\ \mathrm{nm}^{-1}$, off-axis noise r.m.s. $N_\mathrm{off,rms} = 1.22$ ADU, $\sigma_\mathrm{env} = 6.0$ nm)[4] resolves gated domains (CNR ≥ 2.5, $\geq 693\ \mathrm{nm}^2$) across $1.58 \times 10^5\ \mathrm{nm}^2$ (21.5%, active $P_{90}$ modulation 10.22%, peak $\mathrm{CNR}_\mathrm{B} = 10.18$) for Variant B and $6.93 \times 10^4\ \mathrm{nm}^2$ (9.4%, peak $\mathrm{CNR}_\mathrm{A} = 6.61$) for Variant A, with $4.97 \times 10^4\ \mathrm{nm}^2$ (6.78% of interior) exceeding the conservative 5× off-axis-RMS Rose benchmark[8] ($\mathrm{CNR}_\mathrm{tot} \geq 5.0$; Extended Data Fig. 2c). Across $N = 644$ unsaturated $32 \times 32\ \mathrm{nm}^2$ tiles partitioned into seven equal-count $I_0$ bins (Extended Data Fig. 2e), $90^\mathrm{th}$-percentile tile contrast $M_\mathrm{tot}$ rises 2.7× from bright off-Bragg zones (3.87%, mean 1.97 ± 0.13% at $I_0 = 114.3$ ADU) into the dark bend contour (10.56%, mean 4.64 ± 0.42% at $I_0 = 66.9$ ADU), whereas tile-mean $\mathrm{CNR}_\mathrm{tot}$ peaks ($2.62 \pm 0.21$; $P_{90} = 5.39$) across the intermediate-intensity contour flank ($I_0 \approx$ 72–102 ADU, consistent with dynamical two-beam bright-field contrast transfer[9]); idealized shot-noise scaling ($\mathrm{CNR} \propto N_\mathrm{pkt}^{1/2}$) places the peak-core CNR ≈ 5 threshold at ~$4.34 \times 10^5$ packets (~21.7 s at 20 kHz; Extended Data Fig. 2a uses linear Gaussian anti-aliasing $\sigma = 0.39$ nm for display, whereas all metrics in Extended Data Fig. 2b–e are extracted prior to display smoothing).

## Supplementary Note 2 | Harmonic and bend-contour audit of the $2\mathbf{q}_1$ (0.211 $\text{nm}^{-1}$) reflection

We conclude that the secondary FFT reflection at $|2\mathbf{q}_1| = 0.2112\ \text{nm}^{-1}$ in Fig. 1c arises from second-harmonic dynamical bright-field diffraction of the ~9.47-nm clockwise/counter-clockwise vortex-pair repeat ($|\mathbf{q}_1| = 0.1056\ \text{nm}^{-1}$) rather than from separately resolved sub-5-nm real-space sub-fringes. Five independent tests on the un-denoised 4,096 × 4,096 16-bit micrograph (Fig. 1b; 0.218838 nm per pixel across $896.36 \times 896.36\ \text{nm}^2$) and its companion un-filtered 32-bit raw detector stack support this assignment (Extended Data Fig. 1, analyze_fig1b_020_peak.py): (1) Single-sideband Gaussian demodulation at $\mathbf{q}_1$ and $2\mathbf{q}_1$ yields a background-subtracted harmonic amplitude ratio $A_2/A_1 = 0.125$ in defect-free vertical-stripe interiors alongside an ~2-fold crystallographic variant asymmetry across ~89° domain boundaries imaged simultaneously at identical defocus ($A_2/A_1$ = 0.152–0.173 versus 0.064–0.101), ruling out an azimuthally isotropic lens-transfer artifact. (2) Phase-folding defect-free domain interiors onto the fundamental $\mathbf{q}_1$ phase yields a two-harmonic waveform with $A_2/A_1 = 0.101$—well below the $A_2/A_1 > 0.25$ threshold required to split each period into two sub-peaks—and an anti-phase lock $\Delta\phi = \phi_2 - 2\phi_1 = +170.3°$ (global mean +169.7°), producing one rounded bright peak and one sharper dark trough per 9.47-nm vortex pair in bright-field contrast (without excluding sub-5-nm polarization cores below bright-field contrast resolution; Extended Data Fig. 1c). (3) Across the dark diagonal bend contour, $A_2$ drops to the background noise floor inside the contour trough (signed excess power $\Delta P_2 = (-9.2 \pm 12.9) \times 10^3\ \text{a.u.}^2$; $A_2 = 0.000$) even where fundamental vortex-pair contrast persists ($A_1$ = 1,847 a.u.; Extended Data Fig. 1d,e). (4) Across $N = 203$ defect-buffered $32 \times 32\ \text{nm}^2$ sub-regions spanning varying diffraction conditions, $2\mathbf{q}_1$ excess power scales quadratically with fundamental excess power ($\Delta P_2 = \beta_0 + \beta_1 \Delta P_1 + \beta_2 \Delta P_1^2$, yielding positive quadratic curvature $\beta_2 = (+5.97 \pm 2.31_{\text{HC3}}) \times 10^{-10}\ \text{a.u.}^{-2}$, iteratively reweighted least-squares $F_{1,200} = 5.58$, $p = 0.019$, $\chi^2_{\text{red}} = 1.54$; unweighted OLS $p = 3.0 \times 10^{-5}$; linear slope $\beta_1$ indistinguishable from zero; Extended Data Fig. 1f). (5) Repeating the analysis directly on the un-filtered 32-bit raw .dm4 detector stack confirms $|\mathbf{q}_1| = 0.1055\ \text{nm}^{-1}$, $2|\mathbf{q}_1| = 0.2110\ \text{nm}^{-1}$, $A_2/A_1 = 0.080$ and $\Delta\phi = +161.6°$, consistent with second-order dynamical bright-field diffraction nonlinearity ($d^2 I_{\text{BF}}/ds_g^2 < 0$)[9].

## Supplementary Note 3 | Dislocation core-cutoff sensitivity, intrinsic-frame resampling and forward-GPA phase-modulation modelling

Within the 410 × 410 px ($89.7 \times 89.7\ \text{nm}^2$) dislocation ROI ($y$ = 1,955–2,365, $x$ = 2,335–2,745; Fig. 2b,d,e, `run_gpa_fig2.py`)[10], 2 × 2 wrapped plaquette circulation—which is intrinsically integer-valued wherever discrete phase is well-defined and fails explicitly in code if no $|w| > 0.5$ candidate exists—identifies a discrete branch point in the filtered modulation envelope $H_{\mathbf{q}_1}(\mathbf{r})$. Concentric 360-point circular contours ($r$ = 8.0, 10.0, 12.0, 14.0 and 16.0 nm) test spatial persistence around this selected singularity strictly outside the 20% of $\max|H_{\mathbf{q}_1}|$ core-amplitude cutoff (minimum 27.9% at $r$ = 8.0 nm; note that concentric rings on one filtered field are not independent realizations) and maintain $w = -1$ under the fixed image-plane circulation convention for $\mathbf{q}_1 = (-0.1050, +0.0124)\ \text{nm}^{-1}$ ($|w| = 1$), constraining a projected modulation period $b = 1/|\mathbf{q}_1| = 9.46$ nm along $\mathbf{q}_1$ without independently establishing 3D polarization vectors or an atomic-crystal Burgers vector (cross-checking the un-filtered 32-bit raw .dm4 stack recovers the same $w = -1$ singularity at (48.1, 47.9) nm, 3.83 nm from the 16-bit core (46.2, 44.6) nm, well within the 10.6 nm GPA HWHM). Evaluating central finite differences of $\text{Im}[H_{\mathbf{q}_1}{}^{*}\nabla H_{\mathbf{q}_1}]/|H_{\mathbf{q}_1}|^2$ avoids $2\pi$ branch-cut jumps; varying the core-amplitude exclusion cutoff within $R \leq 15.0$ nm across 15%, 20% (nominal), 25%

and 30% of $\max|H_{\mathbf{q}_1}|$ shifts the descriptive $2^{\text{nd}}$-percentile compressive modulation strain from −22.3% to −15.2% (−19.5% nominal) and the $98^{\text{th}}$-percentile tensile value from +24.8% to +17.0% (+21.7% nominal), reflecting aperture-smoothed phase gradients near the core rather than physical near-core crystal strain.

Although the $r_m = 0.050\ \text{nm}^{-1}$ raised-cosine aperture introduces an isotropic 2D PSF with FWHM = 21.3 nm (HWHM = 10.6 nm, characteristic filter scale $1/r_m = 20.0$ nm)[11,12], the 2D directional lobe geometry above the empirical background fluctuation floor discriminates among idealized 2D phenomenological scalar phase-modulation models (Extended Data Fig. 3, `run_si_lobe_elasticity.py`). Constructing a right-handed orthonormal intrinsic vortex basis ($\mathbf{e}_\perp \parallel \mathbf{q}_1 = (-0.1050, +0.0124)\ \text{nm}^{-1}$, $|\mathbf{q}_1| = 0.1057\ \text{nm}^{-1}$, $b = 9.46$ nm; $\mathbf{e}_\parallel$ along the tubes, removing +6.8° camera tilt) centered on the global core coordinates (ROI offset $x_c = 46.2$ nm, $y_c = 44.6$ nm), $\varepsilon_{xx}^{\text{vortex}}$ and $|H_{\mathbf{q}_1}|$ were resampled directly from the full 4,096 × 4,096 GPA fields onto a 361 × 361 grid spanning $\xi_\perp, \xi_\parallel \in [-42.0, +42.0]$ nm (100% strictly in-bounds with zero edge clamping; 0 out-of-bounds pixels also occur inside $r \leq 41.0$ nm within the 410 × 410 px ROI; Extended Data Fig. 3a). Across $2.50 \times 10^6$ filter-correlated defect-free Variant A pixels ($1.20 \times 10^5\ \text{nm}^2$; 45.0 nm border mask, 32.0 nm exclusion disks around $|w| > 0.45$ candidates, $|H_{\mathbf{q}_1}| \geq 0.65P_{95}$), background apparent strain fluctuations—which combine residual real modulation gradients, detector shot noise and GPA spatial correlation—exhibit $\sigma_{\text{bg}} = 2.68\%$ MAD (s.d. 2.77%), defining an empirical $2\sigma_{\text{bg}} = 5.4\%$ fluctuation floor (the 5% threshold lies inside $2\sigma_{\text{bg}}$ and is plotted only for visual completeness, whereas quantitative model comparisons use ≥6% and closed 8–15% contours; Extended Data Fig. 3e,f).

Each lobe was segmented conditionally within its expected half-plane ($\xi_\parallel \geq -2.0$ nm for compressive, $\leq +2.0$ nm for tensile), selecting the largest connected component approaching within $r \leq 12.0$ nm of the core inside $r \leq 41.0$ nm after enforcing the explicit 20% core-amplitude exclusion mask ($|H_{\mathbf{q}_1}| \leq 0.20 \max|H_{\mathbf{q}_1}|$, $r \leq 5.32$ nm; varying the mask across 0–25% shifts 5–15% aspect ratios by ≤0.033). Defining the lobe aspect ratio explicitly as full perpendicular span divided by core-referenced axial reach, $A = \Delta\xi_\perp/|\xi_\parallel|_{\text{max}}$ (invariant to core-hole masking around the origin), experimental curves across $|\varepsilon_{\text{thr}}| \in \{5, 6, 8, 10, 12, 15\}\%$ were benchmarked against synthetic 1,024 × 1,024 px ($224.1 \times 224.1\ \text{nm}^2$, 0.2188 nm per pixel, $\Delta q = 0.0045\ \text{nm}^{-1}$, 15% 2D Tukey boundary taper) scalar phase-modulation micrographs,

$$I_{\text{syn}}(\mathbf{r}) = I_0 + \Delta I \cos\left[\frac{2\pi}{b}\left(\xi_\perp - u_\perp(\xi_\perp, \xi_\parallel)\right)\right] \tag{S1}$$

generated at the exact experimental $\mathbf{q}_1$ and processed with the same $r_m = 0.050\ \text{nm}^{-1}$ GPA filter and 20% core-amplitude exclusion mask (varying synthetic box widths across 115–455 nm or adding $\sigma = 8$ grey white noise shifts model aspect ratios by ≤0.02; note that 2D scalar modulation omits three-dimensional depth-dependent dynamical scattering) across three continuum displacement fields $u_\perp(\xi_\perp, \xi_\parallel)$: (i) an isotropic linear-elastic Volterra crystal edge dislocation ($\nu = 0.30$)[11–13],

$$u_\perp^{\text{Volt}}(\xi_\perp, \xi_\parallel) = \frac{b}{2\pi}\left[\text{atan2}(\xi_\parallel, \xi_\perp) + \frac{\xi_\perp \xi_\parallel}{2(1-\nu)\left(\xi_\perp^2 + \xi_\parallel^2\right)}\right] \tag{S2}$$

(ii) a linearized de Gennes–Pershan smectic-stripe edge dislocation (with nonlinear corrections controlled by $b/(4\lambda)$)[14,15] governed by the smectic elastic length $\lambda = (K/B)^{1/2}$,

$$u_\perp^{\text{smec}}(\xi_\perp, \xi_\parallel) = -\frac{b}{4}\text{sgn}(\xi_\perp)\left[1 - \text{erf}\left(\frac{\xi_\parallel}{2\sqrt{\lambda|\xi_\perp|}}\right)\right] \tag{S3}$$

evaluated in the linearized small-$\lambda$ benchmark ($\lambda = 0.15b = 1.4$ nm) and across $\lambda/b \in \{0.15, 0.35, 0.60, 0.80, 0.85, 1.10, 1.35, 1.65, 2.00\}$ requiring both lobes at every threshold over $|\varepsilon_{\mathrm{thr}}| \in \{6, 8, 10, 12\}\%$ and closed-contour $|\varepsilon_{\mathrm{thr}}| \in \{8, 10, 12, 15\}\%$ alongside the two-sided antisymmetric Brener–Marchenko Cole–Hopf profile $u_\perp(\xi_\perp, \xi_\parallel) = 2\lambda\ \mathrm{sgn}(\xi_\perp)\ \ln\{1 + [\exp(-b/4\lambda) - 1][1 - \mathrm{erf}(\xi_\parallel/2(\lambda|\xi_\perp|)^{1/2})]/2\}$ (matching the published $\xi_\perp > 0$ solution up to a displacement constant and extended odd across $\xi_\perp \rightarrow -\xi_\perp$ to preserve the $2\pi$ phase jump of equation (S3)); and (iii) an isotropic harmonic phase vortex (computed forward-GPA $A = 0.99–1.00$),

$$u_\perp^{\mathrm{iso}}(\xi_\perp, \xi_\parallel) = (b/2\pi)\mathrm{atan2}(\xi_\parallel, \xi_\perp) \tag{S4}$$

Over $|\varepsilon_{\mathrm{thr}}| = 8–15\%$, Volterra ($A = 1.46–1.58$ at $\nu = 0.30$; 1.46–1.75 over 5–15%) and linearized small-$\lambda$ smectic ($A = 2.13–2.19$; 2.13–2.23 over 5–15%; nonlinear Brener–Marchenko $\lambda = 0.15b$ likewise flares at $A_{\mathrm{comp}} = 1.87–1.95$ and $A_{\mathrm{tens}} = 2.35–2.62$, lobe-mean 2.15–2.24) models flare laterally (Extended Data Fig. 3b,c,f). Conversely, experimental tensile ($A = 0.96 \pm 0.17$ to $1.07 \pm 0.04$ over 8–15%) and compressive ($A = 1.27 \pm 0.12$ to $1.33 \pm 0.02$, where $\pm$ denotes $\pm\sigma_{\mathrm{bg}}$ threshold-perturbation sensitivity across correlated single-image thresholds rather than statistical s.e.) lobes remain laterally compact ($\Delta\xi_\perp = 9.3–21.5$ nm over 8–15%; compressive-to-tensile axial reach ratio 0.58–0.71 over 8–15% and 0.43 at 6%, reflecting residual ambient background dilation gradients on the $-\xi_\parallel$ flank rather than weak smectic nonlinearity). Within the discrete linear-smectic model sweep—motivated by smectic vortex theory and condition-dependent Volterra breakdown simulated in polar-skyrmion lattices[16,17]—the best-matching parameter spans $\lambda_{\mathrm{eff}} = 0.85b = 8.0$ nm across closed 8–15% contours (RMSE = 0.076, $A = 1.11–1.22$) to $\lambda_{\mathrm{eff}} = 1.10b = 10.4$ nm across 6–12% (RMSE = 0.074, $A = 1.01–1.11$ over 8–15%, with nonlinear Cole–Hopf aspect ratios agreeing within $\leq 0.022$ across $\lambda = 0.80–1.35b$). Because aspect ratios near unity also approach the forward-GPA isotropic harmonic phase-vortex benchmark ($A = 0.99–1.00$, equation (S4)), $\lambda_{\mathrm{eff}} \approx 0.85–1.10b$ (~8–10 nm; $0.80–1.35b$ across broader threshold weightings) represents a model-dependent threshold-sensitivity bracket excluding flared $\nu = 0.30$ Volterra and $\lambda \ll b$ behaviour rather than a statistical confidence interval or unique elastic mechanism, with STO coupling, closed flux loops and $\nabla \cdot \mathbf{P}$ bending stiffness[18,19] providing plausible physical context.

## Supplementary Note 4 | Optical fluence and absorption scenario, quadrature-debiased contrast quenching and multi-fluence boundary statistics

Incident 343 nm (3.61 eV) fluences of 0.075, 0.20, 0.30, 0.60 and 0.75 mJ $cm^{-2}$ denote nominal $1/e^2$-area fluences $F = 4E_p/(\pi D^2)$—total pulse energy divided by the $D \approx 100\ \mu m$ $1/e^2$ spot area, corresponding to $(1 - e^{-2})F = 0.865F$ spatial mean inside the $1/e^2$ circle and $2F$ on-axis peak fluence across the beam-centered ~0.77–0.90 $\mu m$ UEM field of view (<0.04% ideal Gaussian corner roll-off), with $D$ and $t = 0$ calibrated using established *in situ* pinhole/ablation and plasma-lensing protocols[20,21]. These correspond to areal photon fluences $\Phi_0 = F/\hbar\omega$ of $1.3 \times 10^{14}$, $3.5 \times 10^{14}$, $5.2 \times 10^{14}$, $1.0 \times 10^{15}$ and $1.3 \times 10^{15}$ photons $cm^{-2}$ per pulse across the $d \approx 38$ nm $[PTO_{16}/STO_{16}]_3$ stack (three bilayer repeats, 19.2 nm PTO + 18.7 nm STO, similarly grown via RHEED-assisted PLD on 10-nm-thick $La_{0.7}Sr_{0.3}MnO_3/SrTiO_3$ (001) and transferred onto 20-nm-thick $Si_3N_4$). Using an order-of-magnitude near-edge STO estimate ($\alpha_{\mathrm{STO}} \approx (1–2) \times 10^4\ cm^{-1}$) and PTO bracket ($\alpha_{\mathrm{PTO}} \approx 2 \times 10^4–4 \times 10^5\ cm^{-1}$)[22–25] gives $1/\alpha_{\mathrm{eff}} \approx 48–660$ nm $> d$ (stack transmission ~0.45–0.94, bottom-to-top bilayer ratio ~0.59–0.96, net absorbed fraction $(1 - R)[1 - \exp(-\alpha_{\mathrm{eff}}d)] = 4.15–41.2\%$ at $R = 0.25$, corresponding to absorbed fluences of 3.1–30.9, 8.3–82.3, 12.4–123, 24.9–247 and 31.1–309 $\mu J\ cm^{-2}$) and an initial per-pulse stack-averaged photocarrier density scenario $n_{\mathrm{eh,0}} \approx 1.4 \times 10^{18}$– $1.4 \times 10^{20}$ $cm^{-3}$. For the $F = 0.75$ mJ $cm^{-2}$ stroboscopic pair (`Fig3_PrePump_-65ps_0p75mJcm2_16bit.tif` at −65 ps and `Fig3_PostPump_+20ps_0p75mJcm2_16bit.tif` at +20 ps; 16-bit 3,696 × 3,696 px parent frames at 0.2188 nm per pixel; ~300 $e^-$ per packet; Fig. 3, `run_melting_fig3.py`), $>4.4\sigma$ 3 × 3 MAD hot-pixel despiking across the centered 3,504 × 3,504 px ($y$ = 96–3,600, $x$ = 96–3,600; 766.8 × 766.8 $nm^2$) subfield and integer inter-delay registration ($\Delta x = +14.5$ nm, $\Delta y = +16.3$ nm, $|\Delta \mathbf{r}| = 21.9$ nm; $I_0$ Pearson $r = 0.994 \rightarrow 0.996$) align both delays. High-$q$ (0.150–0.220 $nm^{-1}$) mean-to-median power ratios are 1.440 (−65 ps) and 1.433 (+20 ps; raw post/pre mean noise ratio 0.981); subtracting the matched same-ring off-axis mean ($|\theta - \theta_{A,B}| > 22°$, $N = 46$ bins: $1.84 \pm 0.07$ at −65 ps versus $1.62 \pm 0.06$ at +20 ps, $\Delta = -0.22 \pm 0.09$, Welch $p = 0.018$, raw off-axis ratio 0.867) across $0.090 \leq |\mathbf{q}| \leq 0.116$ $nm^{-1}$ yields 95.9% and 98.6% peak-bin above-background diffraction-peak power reductions (raw 96.0% and 98.7%; integrated ±12° sector reductions 96.8% and 98.5%, raw 96.8% and 98.5%) without off-axis ring elevation. Across 100% of unselected interior pixels, unclamped excess power $\langle |H_{\mathbf{q}_\alpha}|^2 - P_{bg} \rangle$ drops by 95.0% and 98.9%, matching two-quadrature Rician[4] pre-pump top-15% core reductions within the 16-bit dynamic-range window ($64 < I < 65,470$, 89.9% dual-frame coverage: −79.4% and −89.8% amplitude, −95.8% and −99.0% power; shift-registered −79.4% and −89.8%). Four-quadrature debiased 32 × 32 $nm^2$ tiles show −76.1% pooled suppression ($N_{pre} = 474$, mean 359.4 a.u.; $N_{post} = 426$, mean 86.0 a.u.; six $I_0$ strata [24381, 29233) to [48640, 53492) give −68.2%, −81.4%, −49.6%, −80.8%, −78.9% and −71.6%) and −76.1% mean $A_{tot}$ (359.4 → 85.8 a.u.; −77.1% $A_{tot}/I_0$, 0.85% → 0.19%; −96.8% unclamped power) across $N = 420$ spatially matched tile pairs.

For the CNN-free $t = -100$ ps pre-pump fluence series (0.075, 0.30 and 0.60 mJ $cm^{-2}$; 14-frame integer-aligned raw 32-bit float `.dm4` stacks, 4,096 × 4,096 px at 0.218838 nm per pixel; ~500 $e^-$ per packet; Fig. 4, `generate_fig4_fluence_resilience-v2.py`), linear 4-quadrant CMOS offset leveling, Hermitian radial-ring-matched Rayleigh axial speckle clamping across $q_{x,y} = 0$ (preserving natural background speckle across the axes and exact 1.0000 passband gain across both Bragg disks) and fiducial tracking yielded integer shifts of (0, 0), (+40, −297) and (+28, −115) px (fiducial centroid integer-rounding residuals of 0.00, 0.09 and 0.09 nm radial; independent fiducial-masked specimen cross-correlation offsets of 0.86, 1.08 and 0.29 nm), isolating an uninterpolated 3,724 × 3,724 px (815.0 × 815.0 $nm^2$) common subfield ($y$ = 322–4,046, $x$ = 166–3,890 at 0.075 mJ $cm^{-2}$; $y$ = 25–3,749, $x$ = 206–3,930 at 0.30 mJ $cm^{-2}$; $y$ = 207–3,931, $x$ = 194–3,918 at 0.60 mJ $cm^{-2}$) after masking a 15.0 nm radius around the fiducial defect. Sub-pixel refinement tracks Variant A at $|\mathbf{q}_A|$ = 0.0996, 0.1005 and 0.0985 $nm^{-1}$ ($L_A$ = 10.04, 9.95 and 10.15 nm; $\theta_A$ = +15.81°, +14.84° and +15.33°; azimuthal ring SNRs 60.6, 26.9 and 46.2; peak pixel SNRs 356.0, 128.2 and 182.5) and Variant B at $|\mathbf{q}_B|$ = 0.1025, 0.1016 and 0.1029 $nm^{-1}$ ($L_B$ = 9.76, 9.85 and 9.72 nm; $\theta_B$ = +107.35°, +107.09° and +107.19°; $\Delta\theta$ = 88.46°, 87.75° and 88.14°; azimuthal ring SNRs 281.1, 216.9 and 332.1; peak pixel SNRs 1,968.8, 1,470.8 and 2,020.8; apparent 1/FWHM scale $\xi_B$ = 95.2, 95.2 and 117.6 nm). With standard errors from non-overlapping 64 × 64 $nm^2$ 2D spatial block bootstrap ($N = 144$ blocks, $B = 2,000$ resamples), co-registered domain cores exhibit $M_A$ = 1.61 ± 0.07%, 0.97 ± 0.08% and 0.93 ± 0.05% ($A_{A,deb}/\sigma_{off}$ = 3.98, 2.85 and 3.52; classifier fraction 11.8%, 10.4% and 10.5%; active fraction 11.6%, 8.7% and 9.5%; gated fraction 11.6%, 10.2% and 10.4%), $M_B$ = 2.24 ± 0.03%, 1.71 ± 0.03% and 1.94 ± 0.02% ($A_{B,deb}/\sigma_{off}$ = 6.23, 5.21 and 7.35; $I_0$ = 611.9, 674.0 and 727.0 ADU) and global $90^{th}$-percentile $M_{tot}$ = 2.57 ± 0.04%, 1.98 ± 0.04% and 2.17 ± 0.04%—dipping modestly (~23%) at 0.30 mJ $cm^{-2}$ under local diffraction-condition variation before recovering at 0.60 mJ $cm^{-2}$. KD-tree symmetric nearest-contour domain-wall offsets across (0.075, 0.30), (0.30, 0.60) and (0.075, 0.60) mJ $cm^{-2}$ yield interior medians of 6.13, 4.81 and 4.21 nm (IQR = 7.52, 6.90 and 5.11 nm; full-crop medians 6.54, 5.00 and 4.38 nm), gated domain-mask IoU = 0.798, 0.811 and 0.836, and signed-map Pearson correlations $r$ = 0.810, 0.861 and 0.844—confirming demodulated boundary consistency within the ~14 nm Bragg-filter HWHM.

## Supplementary Note 5 | Un-denoised 300-frame OneView DM4 metadata decoding, linear CMOS pre-conditioning and gigashot endurance audit

Model-free CNN-free gigashot reconstruction at $F = 0.20$ mJ $cm^{-2}$ ($f_{rep} = 200$ kHz, physical pre-pump delay $t = -2.5$ ps calibrated via plasma lensing, corresponding to stage coordinate tag `LaserParameter/Delay` = −1,585.0 ps and filename suffix `-1555ps`; Fig. 5, `run_gigashot_fig5.py`) processed all 300 un-denoised 4,096 × 4,096 8-bit gain-normalized Gatan OneView TIFFs (`Scan1_0_1_-1555ps.tif` through `Scan1_0_300_-1555ps.tif`, verified exact three-channel `R = G = B` grayscale with DM4 tag `Acquisition/Parameters/High Level/Processing = 'Gain Normalized'`, distinct from raw 16-bit electron counts). Full-sensor sampling across all 300/300 frames uses the unified physical 15 $\mu$m OneView CMOS pixel pitch divided by `Microscope Info/Actual Magnification` = 68,543.71× = 0.218838 nm per pixel (896.36 × 896.36 $nm^2$; cross-audited frame-by-frame against all 300 paired raw 32-bit float .dm4 detector files in Fig5_DM4_Metadata_and_Linearity_Audit.csv, confirming 210.8 ± 30.9 ADU = 3.87 $e^-$ per pixel per frame, 128.8 ± 1.5 gray, 0.11% zero / 0.11% saturation clipping = ~99.8% unclipped dynamic range, and mean 8 × 8-binned Pearson $r = 0.9843$ across 0.9731–0.9909, with ±1.5% nominal-versus-hardware scale tolerance leaving all relative slopes strictly invariant). Non-fallback recursive decoding of embedded DigitalMicrograph v4 Tag 65027 binary metadata (supporting all scalar integer and floating-point types including 64-bit integer types 11 and 12) verified `DataBar/Exposure Time (s)` = 40.0 s (float64 `dt = 7` in 300/300 frames; exact sum = 12,000.0 s = 200.0 min open-detector integration) and `DataBar/Acquisition Time (OS)` (`dt = 7` in 300/300 frames, 100 ns Windows `FILETIME` ticks from 2023-01-23 22:25:52 to 2023-01-24 05:04:33 local time; 79.97–80.04 s frame cadence, 20.00 ± 0.000 min group step) across $N = 20$ groups of 15 sub-frames spanning 399.3 min (6.66 h). Paired with the experimental beamline configuration (continuous 200 kHz 343 nm specimen excitation without an inter-frame readout shutter), this corresponds to $4.79 \times 10^9$ incident optical pulses ($2.40 \times 10^9$ during open-detector integration). Within each 15-sub-frame group (<600 MB RAM during Stage-1 raw streaming; ~1.3 GB peak during Step-1D 20-group alignment), float32 sub-frames were cleaned of >4.4$\sigma$ hot-pixel spikes (MAD-thresholded 3 × 3 local-mean residuals replaced by 3 × 3 medians) and full-row CMOS offsets ($q_x = 0$), aligned to sub-frame #8 via 4 × 4-binned Gaussian bandpass ($\sigma$ = 1.2–22.0 px) FFT cross-correlation with parabolic sub-pixel refinement (≤0.12 px = 0.03 nm synthetic-shift recovery; all 300 intra-group and 19 inter-group drifts <0.4 4k px, yielding exact (0, 0) integer stacking shifts) and averaged across 15 sub-frames (`Frame_01_sum15.tif–Frame_20_sum15.tif`), giving 0.03 nm intra-group sub-frame centroid spread r.m.s. around each 15-frame group mean (range 0.02–0.05 nm; Group 1 consecutive-step r.m.s. 0.034 nm; motion within each 40 s exposure is integrated) and 0.12 nm net 400-min translation (0.16 nm maximum excursion) across the shared 4,048 × 4,048 px (885.9 × 885.9 $nm^2$) subfield (followed by pure 2-parameter rigid sub-nanometer Bragg-carrier phase co-registration across the 20 group averages prior to forming equal-dose 60-min blocks so sub-period stage drift cannot attenuate multi-frame stripe contrast).

Following 2 × 2 binning (0.4377 nm per pixel) and reflective Gaussian background subtraction ($\sigma$ = 20.0 nm), multi-quadrant OneView horizontal row-readout flicker along $|q_x| < 0.010$ $nm^{-1}$ ($|q_y| \geq 0.022$ $nm^{-1}$) was suppressed via Hermitian radial-ring-matched Rayleigh axial speckle clamping (0.0088–0.0102 $nm^{-1}$ transition, preserving natural background speckle across $q_x = 0$), audited across all 20 frames to preserve exact 1.0000 minimum passband gain across 100% of both Variant A ($|q_x| \geq 0.077$ $nm^{-1}$) and Variant B ($|q_x| \geq 0.01035$ $nm^{-1}$) $r_m = 0.020$ $nm^{-1}$ apertures (99.2% and 98.2% synthetic sinusoid recovery). Per-frame centroid refinement tracked Variant A ($L_A = 9.77 \pm 0.05$ nm, $\theta_A = +14.90 \pm 0.17°$, peak SNR 22.5–85.1) and Variant B ($L_B = 9.68 \pm 0.03$ nm, $\theta_B = +107.71 \pm 0.30°$, acute inter-variant angle $87.2 \pm 0.4°$, peak SNR 15.7–25.9). Disk integration ($r_m = 0.020$ $nm^{-1}$) and real-space $|q_x|$-matched mirror noise-power-debiased demodulation at $(-q_x, +q_y)$ ($A_{min} = 2,500$ $nm^2$, $\sigma_{env} = 16.0$ nm)[4] reveal no statistically significant secular decay (bounding linear drift within confidence limits rather than proving exact zero change): threshold-clipped quadrature Bragg amplitude $A_{tot}$ ($\sum \max[P/S_n - 1, 0]$ over ~1,015 disk pixels) yields relative OLS slope $-0.26 \pm 0.55\%$ per $10^9$ pulses ($p = 0.64$; lag-2 Newey–West 95% confidence interval [−6.5%, +4.0%] across $4.79 \times 10^9$ pulses; Bartlett lags $L$ = 0–4: [−6.6%, +4.1%] to [−6.2%, +3.7%]), whereas subtracting the matched single-frame +45° off-axis clipped noise floor ($C_{bg} = 796.0$) gives off-axis-floor-debiased Bragg amplitude $A_{tot,deb}$ with slope $-0.43 \pm 0.89\%$ per $10^9$ pulses ($p = 0.64$; lag-2 Newey–West 95% CI [−10.6%, +6.5%]), matching $|q_x|$-mirror-debiased $90^{th}$-percentile quadrature contrast $M_{tot} = 0.496 \pm 0.019$ percentage points (slope $-0.59 \pm 0.61\%$ per $10^9$ pulses, $p = 0.34$; lag-2 Newey–West 95% CI [−10.2%, +4.5%], $L$ = 0–4: [−10.5%, +4.8%] OLS or [−10.3%, +4.6%] to [−9.0%, +3.3%] across $L$ = 1–4; single-variant cores $M_A = 0.313 \pm 0.022\%$, $M_B = 0.317 \pm 0.034\%$ exchanging two-beam weight under a +2.0% linear background drift from 129.9 to 132.3 gray levels, 2.3% min-to-max). Within the active two-beam union ($\max[CNR_A, CNR_B] \geq 1.8$ across the three blocks, $0.5A_{min} = 1,250$ $nm^2$ component gate = 29.3% of interior versus 28.2% at 2,500 $nm^2$ across equal-dose 60-min blocks Frames #1–6 [60 min], #8–13 [200 min] and #15–20 [340 min], 270/300 exposures; closed-island benchmarks use full $A_{min} = 2,500$ $nm^2$), Variant A share is $f_A = 38.67 \pm 2.08\%$, and macroscopic footprints remain stationary within the ~33 nm combined demodulation/contour HWHM: active-zone signed-CNR $r = 0.830 \pm 0.086$ across strictly disjoint Frames #7–20 against initial Frames #1–6 (range 0.68–0.96, $N = 14$; $0.873 \pm 0.094$ across all 20 frames; 60-min block $r = 0.93$ at 200 min and 0.77 at 340 min). Within the continuously illuminated two-beam bend-contour band plotted in Fig. 5d (3-block mean quadrature CNR $\geq 2.20$), unbroken $M_B = M_A$ A–B domain-wall zero-crossing contours exhibit KD-tree symmetric median offsets of 4.3 nm (#1–6 versus #8–13), 35.5 nm (#8–13 versus #15–20) and 34.5 nm (#1–6 versus #15–20) with 95.1–97.6% persistent-band pixel-wise variant agreement (97.6%, 95.1% and 95.1%), consistent with an empirical in-band Fourier Monte Carlo 90% stationary shot-noise localization band (16.2 nm stationary shot-noise pairwise median using single-block $|q_x|$-mirror aperture noise PSDs), while full three-block active-union footprints (including outer bend-contour visibility edges) show 90.5–94.8% union agreement and closed-island median offsets of 26.4, 8.9 and 26.4 nm. Display panels in Fig. 5a–c apply a per-block data-dependent 2D adaptive Wiener filter $G(\mathbf{q}) = \max[S_s(\mathbf{q}) - 1.8S_n, 0]/S_s(\mathbf{q}) \in [0, 1]$ ($>0.26$ $nm^{-1}$ roll-off; unfiltered/unleveled panels and callouts exported via `--no-display-filter`) with co-registered $130 \times 130$ $nm^2$ Variant B ($x$ = 140–270 nm, $y$ = 165–295 nm) and Variant A ($x$ = 475–605 nm, $y$ = 325–455 nm) callouts.

## Supplementary Note 6 | Computational workflows and deterministic open-source Python scripts

All quantitative analyses and figure panels in the main text and Extended Data are reproduced deterministically without manual point-picking in Python (≥3.10; NumPy, SciPy, Pillow/tifffile and Matplotlib) using nine standalone companion scripts:

1. **Baseline 10 kHz UEM versus raw thermionic TEM audit (`generate_fig1_panels_b_to_e.py`).** Processes `Fig1b_UEM_10kHz_15x40s_Stacked_16bit.tif` (with dual-track raw 32-bit `Fig1b_UEM_10kHz_15x40s_RawDM4_Mean_32bit.tif` check) and raw 32-bit `Fig1d_TEM_4s_RawDM3_32bit.tif` at unified 0.2188 nm per pixel via linear CMOS pre-conditioning, 8%-Tukey 2D FFTs, blind 0.25°-step azimuthal scanning and SVD regression, unstretched linear-spectrum SNR/inverse-linewidth/Thong-statistic[5] evaluation and Rician-debiased[4] domain-modulation mapping, exporting 600 d.p.i. Fig. 1b–e.

2. **Rapid-acquisition 20 kHz raw UEM quality, 1-FRC and bend-contour contrast-transfer audit (`generate_fig_s1_20khz_audit.py`).** Processes `EDFig2_UEM_20kHz_90s_RawDM3_32bit.tif` (flags `--uem`, `--output`, `--dpi`, `--panels-ab-only`, `--csv`) to execute orthogonal-variant SVD locking, disk-integrated $2\mathbf{q}_1$ significance testing, scintillator-decoupled neighbor-independent $4 \times 4$-superpixel split-image isotropic and $\pm 18°$ directional 1-FRC[6,7], $5\times$ off-axis-RMS threshold ($\mathrm{CNR} \geq 5$, cf. Rose benchmark[8]) domain mapping and $32 \times 32$ $\mathrm{nm}^2$ bend-contour contrast-transfer binning[9], exporting 600 d.p.i. Extended Data Fig. 2.

3. **Defect and domain-wall ROI magnification and programmatic vector-schematic rendering (`generate_fig2_panels_a_to_c.py`).** Processes `Fig1b_UEM_10kHz_15x40s_Stacked_16bit.tif` (4,096 × 4,096 px, 0.2188 nm per pixel; flags `--input`, `--output`, `--dpi`, `--pdf`) via exact 410 × 410 px ($89.7 \times 89.7$ $\mathrm{nm}^2$) ROI callout extraction and deterministic Matplotlib vector rendering of the stacked two-tier Volterra-crystal versus non-Volterra polar-vortex dislocation comparison schematic and ~89° domain-wall schematic (plus optional full 6-panel Figure 2 assembly via --gpa-bottom and --full-output), exporting 600 d.p.i. Fig. 2a–c.

4. **Bragg-filtered geometric phase analysis (`run_gpa_fig2.py`).** Executes raised-cosine ($r_m = 0.050$ $\mathrm{nm}^{-1}$) satellite demodulation[10] on the 4,096 × 4,096 10 kHz UEM frame, explicit $2 \times 2$ plaquette singularity localization, concentric-contour ($r$ = 8–16 nm) modulation-phase persistence verification ($w = -1$), branch-cut-free complex-envelope finite-difference phase differentiation, 15–30% core-cutoff sensitivity audits and hyperbolic-tangent 89.1° domain-wall fitting, plus dual-track raw 32-bit .dm4 singularity cross-verification, exporting Fig. 2d–f.

5. **Intrinsic dislocation-lobe morphology and forward-GPA phase-modulation benchmark (`run_si_lobe_elasticity.py`).** Resamples full-frame $\varepsilon_{xx}^{\mathrm{vortex}}(\mathbf{r})$ into the intrinsic vortex basis (+6.8° tilt removed, 0% boundary clamping), calibrates the empirical defect-free MAD strain fluctuation floor ($2\sigma_{\mathrm{bg}} = 5.4\%$), segments 20%-core-masked 5–15% isostrain lobe aspect ratios $A = \Delta\xi_{\perp}/|\xi_{\parallel}|_{\max}$ and runs 1,024 × 1,024 Tukey-tapered forward-GPA synthesis across isotropic Volterra[11,13], de Gennes–Pershan smectic[14,15] ($\lambda_{\mathrm{eff}}$ = 0.85–1.10$b$ = 8.0–10.4 nm sensitivity bracket, plus antisymmetric Brener–Marchenko Cole–Hopf verification) and computed isotropic harmonic phase-vortex models, exporting Extended Data Fig. 3 and `FigS_Lobe_Morphology_Metrics.csv`.

6. **Spatial-demodulation harmonic audit of the $2\mathbf{q}_1$ peak (`analyze_fig1b_020_peak.py`).** Executes five-stage harmonic auditing on `Fig1b_UEM_10kHz_15x40s_Stacked_16bit.tif` and `Fig1b_UEM_10kHz_15x40s_RawDM4_Mean_32bit.tif`, polar Gaussian demodulation with Parseval-scaled radial-flank controls, geometric-phase unit-cell two-harmonic Fourier reconstruction and $N = 203$ tile IWLS and OLS quadratic excess-power regression with spatial block-bootstrap validation[9], exporting Extended Data Fig. 1.

7. **Reversible photoinduced contrast-quenching and phase-memory audit (`run_melting_fig3.py`).** Processes 16-bit parent frames `Fig3_PrePump_-65ps_0p75mJcm2_16bit.tif` (−65 ps) and `Fig3_PostPump_+20ps_0p75mJcm2_16bit.tif` (+20 ps) at 0.75 mJ $\mathrm{cm}^{-2}$ across the centered $766.8 \times 766.8$ $\mathrm{nm}^2$ subfield, auditing inter-delay registration, same-ring mean-matched peak-bin and $\pm 12°$ sector above-background diffraction-peak power quenching, Welch off-axis ring bounds, unselected all-interior unclamped excess power, two-quadrature Rician core amplitudes and four-quadrature power-debiased[4] $A_{\mathrm{tot}}(\mathbf{r})$ maps across six $I_0$ strata and $N = 420$ spatially matched tiles, exporting Fig. 3.

8. **Multi-fluence CNN-free raw .dm4 pre-pump contrast and boundary-contour audit (`generate_fig4_fluence_resilience-v2.py`).** Performs linear CMOS pre-conditioning with Hermitian radial-ring-matched Rayleigh axial speckle clamping, fiducial-locked integer co-registration ($815.0 \times 815.0$ $\mathrm{nm}^2$) and specimen cross-correlation audits on 14-frame raw 32-bit stacks `Fig4_PrePump_-100ps_0p075mJcm2_RawDM4_32bit.tif`, `Fig4_PrePump_-100ps_0p30mJcm2_RawDM4_32bit.tif` and

`Fig4_PrePump_-100ps_0p60mJcm2_RawDM4_32bit.tif` across 0.075, 0.30 and 0.60 mJ $cm^{-2}$, azimuthal/radial spectral benchmarking, $I_0$-decoupled contrast extraction with $64 \times 64$ $nm^2$ block-bootstrap uncertainties, KD-tree nearest-contour offsets and gated domain-mask IoU, exporting Fig. 4.

9. **Gigashot 300-frame streaming reconstruction and endurance audit (`run_gigashot_fig5.py`).** Decodes non-fallback DM4 Tag 65027 timestamps, exposures and hardware magnification across all 300 8-bit gain-normalized OneView TIFFs `Scan1_0_1_-1555ps.tif`–`Scan1_0_300_-1555ps.tif` (<600 MB Stage-1 streaming RAM, ~1.3 GB peak Step-1D alignment; flags `--reanalyze`, `--plot-only`, `--no-display-filter`), executes $>4.4\sigma$ $3 \times 3$ mean-residual MAD despiking, parabolic-refined integer-shift 15-sub-frame averaging, Hermitian radial-ring-matched Rayleigh axial CMOS row-flicker clamping, clipped and off-axis-debiased Bragg/real-space Newey–West HAC regressions ($L$ = 0–4), 2-parameter rigid sub-nanometer Bragg-carrier co-registration, $|q_x|$-matched mirror noise-power debiasing, equal-dose 60-min (#1–6, #8–13, #15–20) persistent two-beam A–B domain-wall and 90% stationary shot-noise Monte Carlo audits, linear trendline/95%-CI endurance rendering and per-block adaptive Wiener panel rendering, at unified 0.2188 nm per pixel (paired with 300-frame raw .dm4 linearity audit Fig5_DM4_Metadata_and_Linearity_Audit.csv), exporting Fig. 5 and `Fig5_Gigashot_Summary.csv`.

## Supplementary References